\documentclass[lettersize,journal]{IEEEtran}

\usepackage{color}
\usepackage{rotating}
\usepackage{wrapfig}
\usepackage[caption=false,font=normalsize,labelfont=sf,textfont=sf]{subfig}
\graphicspath{{figures/}}
\usepackage{multirow} 
\usepackage{amsmath}
\usepackage{graphicx}
\usepackage{amssymb,booktabs,array}
\usepackage{arydshln}
\usepackage{cite}
\usepackage{url}
\usepackage[hidelinks]{hyperref}
\newcommand{\Description}[1]{}
\usepackage[T1]{fontenc}
\DeclareUnicodeCharacter{00B3}{\textsuperscript{3}}

\definecolor{olive}{rgb}{0.5, 0.5, 0.0}

\definecolor{fcolor}{rgb}{0.98, .851, .835}

\definecolor{scolor}{rgb}{.729, .784, .827}
\definecolor{docolor}{rgb}{0.6941, 0.8667, 0.9412}
\usepackage{xspace}
\newcommand*{\eg}{e.g.\@\xspace}

\newcommand{\ssection}[1]{\noindent{\textbf{#1}}}

\title{\texorpdfstring{R\textsuperscript{3}Coach}{R3Coach}: Reconstruction, Recommendation, and Responsive Guidance for In-situ XR Fitness Training}
\author{Xulong~Tang\IEEEauthorrefmark{1}, Kaixing~Yang\IEEEauthorrefmark{1}\IEEEauthorrefmark{2}, Difan~Jia, Baoming~Zhang,
Yuxiao~Wang, Omeed~E.~Ashtiani, Ruiyu~Mao,
Chandramallika~Basak, Xiaohu~Guo, Balakrishnan~Prabhakaran, and Rawan~Alghofaili%
\thanks{\IEEEauthorrefmark{1}\,Co-first authors.\quad \IEEEauthorrefmark{2}\,Project Leader.}%
\thanks{\looseness=-1\relax X.~Tang, D.~Jia, B.~Zhang, Y.~Wang, O.~E.~Ashtiani, R.~Mao, C.~Basak, X.~Guo, and R.~Alghofaili: The University of Texas at Dallas, Richardson, TX, USA; K.~Yang: Renmin University of China; B.~Prabhakaran: AI Plus Institute, University at Albany, State University of New York, Albany, NY, USA.}}

\hypersetup{pdfauthor={Xulong Tang, Kaixing Yang, Difan Jia, Baoming Zhang, Yuxiao Wang, Omeed E. Ashtiani, Ruiyu Mao, Chandramallika Basak, Xiaohu Guo, Balakrishnan Prabhakaran, Rawan Alghofaili}}
\begin{document}
\maketitle

\begin{abstract}
Low-intensity exercise has become a common choice for at-home fitness. Despite advances in immersive fitness training, existing systems still lack a unified in-situ training loop. They provide limited support for real-time self-observation and intent-driven movement selection, while corrective feedback remains difficult to act on without interrupting practice. To address these challenges, we present R³Coach, a multi-agent in-situ extended reality (XR) system for low-intensity fitness training. Inspired by the exercise-prescription framework in physical education, R³Coach implements a training paradigm through three agents. The Reconstruction agent reconstructs the learner’s body in real time for immediate self-awareness and in-situ comparison. Recommendation uses the learner’s intent and pose to retrieve previewable movements matching evolving practice goals. Responsive Guidance grounds feedback in the learner’s current state and generates executable corrective transitions toward the target movement. Our evaluations provide evidence of R³Coach’s usability and potential effectiveness in supporting low-intensity fitness training while maintaining practice continuity. Code will be released upon acceptance. \url{https://github.com/XulongT/R3Coach}
\end{abstract}

\begin{figure*}[t]
  \centering    
  \includegraphics[width=\textwidth]{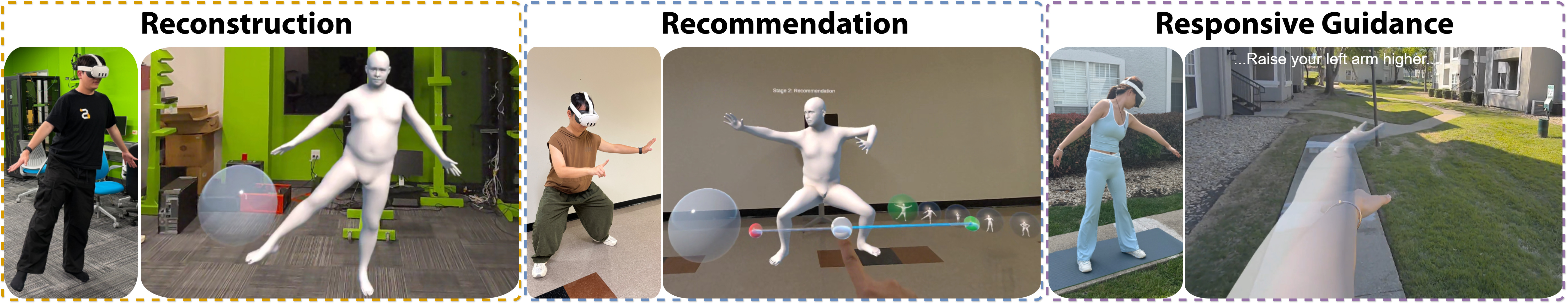}
  \par\vspace{-7pt}
  \caption{R$^3$Coach supports in-situ XR fitness training through three agents: (a) Reconstruction for real-time self-visualization, (b) Recommendation for intent-aligned movement retrieval and preview, and (c) Responsive Guidance for actionable correction.}
  \Description{Three paired photographs and headset views illustrate in-situ exercise with R3Coach. From left to right, (a) Reconstruction displays a full-body learner avatar beside a translucent crystal-ball control; (b) Recommendation displays an expert avatar above a playback slider and a row of movement thumbnails; and (c) Responsive Guidance overlays a translucent virtual arm on the learner's outstretched arm, with a text cue to raise the left arm higher. The surrounding physical environment remains visible in each headset view.}
  \label{fig:teaser}
  \par\vspace{-15pt}
\end{figure*}

\section{Introduction}\label{sec:introduction}
\IEEEPARstart{A}{t-home} fitness has become a common part of everyday wellness, and many people now learn low-intensity routines such as yoga, Tai chi, and Pilates from instructional videos on streaming platforms (\eg, YouTube and TikTok)~\cite{gary2004home, sharma2006exercise, parker2021use}. Learners alternate between watching instructional videos and performing movements, dividing their attention among the video, the mirror, and their own body. These frictions interrupt practice, reduce confidence, and make it difficult to receive guidance that matches the learner’s immediate intent and physical state~\cite{jo2023flowar}. These limitations motivate in-situ extended reality (XR) training systems that reduce delayed self-checking, attention switching, and interaction overhead during practice.

Recent at-home training systems have improved augmented instruction, self-visualization, and corrective feedback. However, they still lack an integrated learning flow that combines real-time self-understanding, intent-driven practice selection, and beginner-friendly guidance. Specifically, existing systems exhibit three key limitations:
(1) Limited support for linking self-observation with target-relative deviations and corrective transitions, making alignment errors difficult to assess and address in situ.
(2) Limited intent-driven motion recommendation, making it difficult to adapt practice goals on the fly or quickly identify movements that match the learner’s immediate needs.
(3) Interaction overhead and delayed feedback, which disrupt training flow and limit timely corrective guidance.

First, many XR fitness systems improve how demonstrations are delivered, including mobile image displays~\cite{nakamura2005dance}, virtual reality (VR)-based first-person avatar instructors~\cite{hoang2016onebody}, augmented reality (AR) video overlays~\cite{jo2023flowar}, and reconstructed sports videos for imitation learning~\cite{wu2025sports}. Recent advances in AI-generated content can provide material for movement demonstrations through tasks including speech-to-gesture~\cite{kucherenko2020gesticulator,zhu2023taming,zhang2026streamtalk}, music-to-dance~\cite{yang2026mathdance,yang2026tokendance,yang2024codancers,yang2025cohedancers,yang2026macedance,yang2026omnidance}, and text-to-motion~\cite{zhang2023generating,chen2023executing,yang2026flashmotion}. Perspective, mirror, and avatar designs also support learners in observing their own movements and comparing them with reference demonstrations~\cite{yu2020perspective,dietz2025vreflect,ma2024avattar}. However, these approaches still offer limited support for connecting the learner's current pose, target-relative deviations, and corrective transitions, making it difficult to translate self-observation into corrective action. Second, many coaching systems still rely on pre-authored routines or fixed scenarios, which limits how learners adapt practice goals as their needs evolve. Prior work has explored intent-aware personalization~\cite{van2018enhancing,he2014recfit,rabbi2015mybehavior,asgari2025perfect,desai2023using,pu2025promemassist,shin2025planfitting} and controllable motion synthesis~\cite{tang2026customdance,tang2026dance,yang2025megadance}, but translating personalized activity advice into previewable 3D movements grounded in the learner's current posture and immediate intent remains a challenge. Third, accessing coaching feedback can interrupt practice flow. Prior systems provide visual cues, video annotations, visual comparisons, and generated corrective animations~\cite{clarke2020reactive,semeraro2022visualizing,dos2018exploring,wang2019ai,cheng2025vismimic}, but manual interface operations can disrupt continuous practice and recording-based feedback workflows can delay guidance through subsequent processing and authoring.

To address these gaps, we draw on a framing from physical education, which treats exercise training as a prescription-like process that (1) assesses a learner's current activity state, (2) prescribes activities aligned with goals and preferences, and (3) oversees execution with ongoing correction~\cite{thompson2020exercise}. Guided by this framing and our formative interviews with low-intensity fitness experts, we introduce a training paradigm that connects self-awareness, practice selection, and actionable correction.

We present \textbf{R$^3$Coach}, a multi-agent XR fitness training system for novice learners practicing low-intensity exercise. R$^3$Coach implements the proposed training paradigm through three agents: \textbf{Reconstruction, Recommendation, and Responsive Guidance}. Reconstruction recovers the learner’s 3D motion from a commodity webcam and renders an adjustable avatar for in-situ self-observation. Recommendation combines the learner’s anchor pose and spoken request to retrieve previewable 3D movement candidates from the fitness library. When learners request correction, Responsive Guidance assesses their current pose against a target pose within the selected movement. When correction is needed, it provides concise corrective cues and a generated transition toward that target. Learners interact with these agents through voice commands and gestures.

In summary, we contribute:
(1) A training paradigm for low-intensity fitness, informed by exercise-prescription principles and formative interviews, that integrates state assessment, personalized practice prescription, and ongoing corrective supervision.
(2) \textbf{R$^3$Coach}, a multi-agent XR system that implements this paradigm through three agents: \textbf{Reconstruction} for in-situ self-observation, \textbf{Recommendation} for intent-driven movement selection, and \textbf{Responsive Guidance} for actionable corrective guidance.
(3) Extensive studies evaluating the proposed paradigm, demonstrating R$^3$Coach’s effectiveness in supporting immediate task performance and practice continuity, and examining the contributions of key agent components.

\section{Related Work}

\subsection{Motion Visualization}
Motion visualization supports motor learning by making body state, temporal evolution, and performance deviations perceptually accessible~\cite{hu2010motion, yu2024design}. Prior work can be broadly organized into \textbf{Global Motion} visualizations that summarize whole-body dynamics, and \textbf{Local Guidance} visualizations that surface actionable cues for execution.

\ssection{Global Motion} is
a line of work that focuses on global representations that help users understand the overall structure of movement sequences.
Typical approaches summarize motion capture or pose sequences via selected keyframes, abstract depictions~\cite{yasuda2008motion, oshita2019motion, tang2026dance}, or reduced representations that convey long-horizon patterns and transitions~\cite{alemi2014mova, hu2010motion}.
Related visualization techniques use compact layouts to summarize temporal event pathways~\cite{wongsuphasawat2012exploring}, present action hierarchies~\cite{dong2024lucidaction}, or encode pose relationships (e.g., similarity, transition structure) for browsing, comparison, and motion pattern analysis~\cite{pretorius2006visual, blaas2009smooth}.
In sports and skill training, global analytics further enable cross-performer comparison through aggregated movement trajectories~\cite{chu2021tivee} and performance curves that reveal trends and anomalies over time~\cite{guo2022dancevis, wang2019ai}.

\ssection{Local Guidance} is
another line of work that emphasizes local coaching cues that translate motion understanding into actionable feedback~\cite{fieraru2021aifit, liu2022posecoach}.
In 2D video-based settings, systems commonly overlay trajectories, skeletons, or glyph-based joint/angle indicators to highlight key spatial directions, pose attributes, and deviations, enabling users to compare their movements against references and adjust accordingly~\cite{clarke2020reactive}.
Some methods augment specific body parts (e.g., muscles, joints, or regions requiring extension) to draw attention to targeted corrections~\cite{agentcoach2026, zhang2023posevec, semeraro2022visualizing, tang2015physio, fidalgo2025exploring}.
Advances in human pose estimation support the reconstruction of 3D body states from images~\cite{liu2022recent, sarafianos20163d}.
Recent AR/VR approaches provide spatial coaching cues~\cite{wu2021spinpong} and multi-view motion observation to support movement understanding and correction~\cite{wu2023ar, lin2021towards, ma2024avattar, ihara2025video2mr, wen2024augmented}.

However, these systems offer limited integration of Global Motion overviews and Local Guidance cues because consistently linking the learner's current pose, target-relative deviations, and corrective transitions remains a challenge.
R$^3$Coach's Reconstruction agent establishes this link through a shared 3D learner representation, connecting real-time, multi-view self-inspection with Responsive Guidance's on-demand corrective feedback and animations from the captured pose toward the same target.

\subsection{Intent-driven Recommendation}
Personalized activity recommendation aims to align exercise suggestions with users' goals and circumstances~\cite{said2025early}.
Reviews document the range of user models and personalization strategies across health and physical activity interventions~\cite{de2021health,ghanvatkar2019user,de2025recommender}. Prior work supports personalization through contextual information, behavioral adaptation, and conversational or proactive assistance.
Context-aware systems tailor coaching to the user's situation~\cite{van2018enhancing} and recommend activities based on time, location, and environmental constraints~\cite{he2014recfit}.
Behavior-based approaches learn from daily activity patterns~\cite{rabbi2015mybehavior} or combine behavioral and physiological data to adapt exercise recommendations~\cite{asgari2025perfect}.
Conversational approaches support exercise-plan refinement through dialogue~\cite{shin2025planfitting}, while participatory work examines voice-based delivery of physical activity programs for older adults~\cite{desai2023using}.
Related proactive assistants use working-memory models to identify appropriate moments for help~\cite{pu2025promemassist}.

However, moving from personalized activity advice to in-situ movement selection requires translating both the learner's immediate goal and current posture into concrete motion candidates that can be inspected before practice.
R$^3$Coach's Recommendation agent addresses this need by converting the captured anchor pose and spoken intent into a retrieval query and presenting the retrieved 3D motions for preview and selection.

\subsection{Immersive Physical Training}
Immersive physical training systems bring demonstrations and coaching cues into the practice environment to support embodied skill learning~\cite{kuhail2022exploring,soltani2020augmented,cheng2024viscourt}.
Recent systems commonly emphasize two capabilities: (1) demonstration and self-observation and (2) corrective feedback.

\ssection{Demonstration and Self-Observation} approaches present reference movements through mobile image displays~\cite{nakamura2005dance}, first-person avatar instruction~\cite{hoang2016onebody}, and AR video overlays~\cite{jo2023flowar}.
Related video-based approaches augment instructional content with visual cues~\cite{semeraro2022visualizing} or reconstruct 3D motions for animation authoring~\cite{wang2022videoposevr} and immersive training~\cite{wu2025sports}.
Perspective, mirror, and avatar designs further support learners in observing their own movements and comparing them with reference demonstrations~\cite{yu2020perspective,dietz2025vreflect,ma2024avattar}.

\ssection{Corrective Feedback} is delivered through instructor-authored video annotations~\cite{dos2018exploring} and automated movement analysis that provides visual comparisons or exemplar-based suggestions~\cite{clarke2020reactive,wang2019ai}.
VisMimic extends feedback authoring by using a motion-chain representation to generate corrective animations and textual descriptions~\cite{cheng2025vismimic}.

However, these systems' instructional support for learners can be limited by manual interface operations that interrupt practice and by recording-based feedback workflows that require subsequent processing and authoring.
R$^3$Coach addresses these burdens through voice-triggered and gesture-assisted interaction, while its Responsive Guidance agent automatically generates corrective cues and animations on demand, streamlining feedback production and thereby improving feedback timeliness and effectiveness.

\section{Formative Study}
To ground the design of our XR fitness coaching system, we conducted a formative study through semi-structured, in-person 1-on-1 interviews with experienced yoga practitioners, including coaches. We used yoga as a representative entry point within low-intensity fitness because it foregrounds alignment, controlled transitions, and self-guided practice challenges that also arise in other low-intensity routines.
\subsection{Participants and Procedure}
We recruited $10$ participants with prior yoga training experience (yoga experience: $M{=}6.8$ years, $SD{=}4.6$).
Among them, $7$ participants had yoga coaching experience (coaching experience: $M{=}3.5$ years, $SD{=}1.5$).
Each interview lasted approximately 15--30 minutes and was conducted face-to-face.
All sessions were audio-recorded and converted into text for analysis. Four researchers analyzed the transcripts using design-oriented content analysis and affinity diagramming, then reached consensus on the four findings.
Our interview guide covered three recurring topic areas:
(1) \textit{Yoga training experiences}: participants described how they learned yoga, including both in-person classes and online/video-based self-training;
(2) \textit{Challenges and pain points}: participants reflected on difficulties encountered during learning and practice, how these issues affected training outcomes, and strategies they used to cope with them;
(3) \textit{Coaching experiences}: for participants with coaching backgrounds, we asked about challenges in instruction, common learner mistakes, and typical learner feedback, aiming to capture issues from both instructor and learner perspectives.

\subsection{Formative Findings}
Across interviews, we identified four recurring findings that reflect learners' difficulties during practice and coaches' challenges in providing personalized instruction:

\noindent\textbf{\colorbox{fcolor}{FF1}}~{\bf Limited self-understanding and lack of correction during self-training.}
Participants noted that learners often struggle to understand their own body configuration and alignment.
Without an instructor, self-training lacks reliable comparison and timely correction, which reduces training effectiveness and may increase injury risk.

\noindent\textbf{\colorbox{fcolor}{FF2}}~{\bf Learner-centric education is difficult to scale.}
Participants highlighted that learners have diverse goals and preferences (e.g., which poses to learn, which body parts to focus on, and how challenging the practice should be).
While 1-on-1 coaching can tailor content effectively, such personalization is time- and labor-intensive and thus difficult to scale beyond individualized sessions.

\noindent\textbf{\colorbox{fcolor}{FF3}}~{\bf Feedback is often not actionable in the moment.}
Even when coaches provide demonstrations and verbal feedback, learners may have difficulty interpreting the feedback and applying it to their own bodies.
Participants described a gap between knowing what is wrong and knowing how to correct it.

\noindent\textbf{\colorbox{fcolor}{FF4}}~{\bf Low-intensity fitness practice relies on fluid transitions, but learning frequently breaks flow.}
Participants emphasized that yoga is not only about isolated poses but also about fluid transitions that build balance, control, and strength. We generalize this finding to other low-intensity fitness routines, where continuity between movements is similarly important for pacing, control, and embodied understanding.
However, video-based learning and manual checking frequently interrupt practice flow (e.g., pausing/rewinding, switching attention between screen and body, searching for the next pose, or stopping to interpret instructions), undermining continuity and engagement.

\subsection{Design Objectives}
\begin{figure}[tbp]
  \centering
  \includegraphics[width=\linewidth]{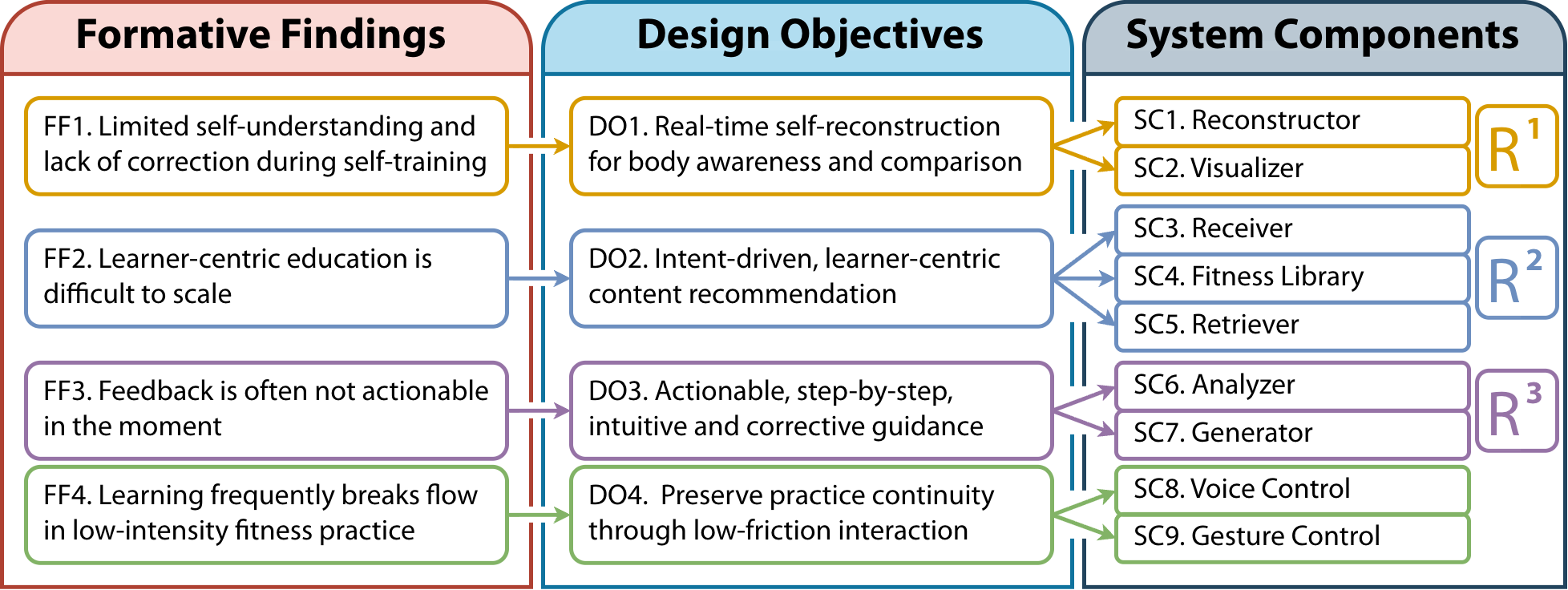}
    \par\vspace{-7pt}
  \caption{Formative study summary: four recurring findings motivate four design objectives and their mapping to R$^3$Coach components.}
  \Description{A three-column diagram links four formative findings to design objectives and nine system components. Each finding points to its corresponding objective, which branches to the relevant components. From top to bottom, limited self-understanding leads to real-time self-reconstruction, supported by Reconstructor and Visualizer; difficulty scaling learner-centric education leads to intent-driven recommendation, supported by Receiver, Fitness Library, and Retriever; feedback that is hard to act on leads to step-by-step corrective guidance, supported by Analyzer and Generator; and disrupted practice flow leads to interaction for practice continuity, supported by Voice Control and Gesture Control.}
  \label{fig:formative-study}
    \par\vspace{-10pt}
\end{figure}

Grounded in these findings and considering the limitations of prior work, we derive four design objectives. We map these objectives to the components of the Reconstruction ($R^{1}$), Recommendation ($R^{2}$), and Responsive Guidance  ($R^{3}$) agents and to their shared interaction mechanisms (Figure~\ref{fig:formative-study}).

\noindent\textbf{\colorbox{docolor}{DO1}}~{\bfseries Provide real-time self-reconstruction for body awareness and comparison.}
To address \textbf{\colorbox{fcolor}{FF1}}, the system should help learners perceive their current movement and alignment with minimal setup.
This motivates real-time, markerless reconstruction of the learner's motion and an intuitive visualization that supports self-awareness and comparison against a target reference.
This objective was directly reflected in participants' requests for self-observation and side-by-side comparison, e.g., \textit{``It would be great to put my pose next to the instructor’s and compare them directly, not just guess''} (FP3).

The Reconstruction agent addresses this objective through two complementary components, Reconstructor and Visualizer:
\colorbox{scolor}{\textbf{SC1: Reconstructor:}} reconstructs the learner’s 3D motion in real time, providing motion data for visualization within Reconstruction and for use by the other agents.
\noindent\colorbox{scolor}{\textbf{SC2: Visualizer:}} visualizes the reconstructed 3D motion and supports viewport adjustments for both the learner avatar and expert avatar; it also enables both first-person and third-person viewing modes.

\noindent\textbf{\colorbox{docolor}{DO2}}~{\bfseries Support intent-driven, learner-centric content recommendation.}
To address \textbf{\colorbox{fcolor}{FF2}}, the system should personalize what to practice next (movement category and focus area) based on intent and current motion state, without requiring manual, coach-by-coach authoring.
This motivates an intent-driven recommendation module that retrieves and suggests suitable movement candidates or short practice segments aligned with the learner’s needs.
Participants explicitly asked for efficient, learner-centric recommendation, e.g., \textit{``Sometimes I just don’t know what I should practice next''} (FP1). \textit{``It is difficult to tailor one-on-one instruction to each learner. It takes too much time and effort''} (FP7).

The Recommendation agent addresses this objective through Receiver and Retriever, supported by the Fitness Library:
\colorbox{scolor}{\textbf{SC3: Receiver:}} takes the user's snap-captured anchor pose and spoken request, uses MLLM(Gemini)~\cite{yin2024survey, team2023gemini} to convert them into a retrieval-ready text query, and encodes the starting state, body focus, goal, style, and requested genre needed for recommendation.
\colorbox{scolor}{\textbf{SC4: Fitness Library:}} combines motion-captured data from MOYO with motions reconstructed from online instructional videos and adds receiver-aligned expert annotations of each movement's type, body focus, motion variation, and exercise benefit so retrieval can better match how learners describe what they want to practice.
\colorbox{scolor}{\textbf{SC5: Retriever:}} performs low-latency text retrieval over the Fitness Library with five self-trained genre-specific text retrievers, ranking motions from the Receiver-produced text query and returning top-$K$ motion sequences for selection.

\noindent\textbf{\colorbox{docolor}{DO3}}~{\bfseries Deliver actionable, step-by-step corrective guidance.}
To address \textbf{\colorbox{fcolor}{FF3}}, feedback should be immediately actionable: it should indicate where the mismatch is and how to move from the current movement state toward the target.
This motivates responsive guidance that combines (i) concise error localization and (ii) short correction demonstrations that are feasible from the learner’s current state.
Participants emphasized the need for more direct and intuitive correction, e.g., \textit{``Even if someone points out the mistake, I still don’t know how to fix it step by step''} (FP1).

The Responsive Guidance agent addresses this objective through Analyzer and Generator:
\colorbox{scolor}{\textbf{SC6: Analyzer:}} grounds the user's snap-captured pose within the selected movement and checks mean 3D keypoint errors across body regions to determine whether correction is needed. When correction is needed, it identifies the violating joints within the triggered regions and uses Gemini 3.1 Pro to generate text-to-motion-friendly corrective cues with at most two action phrases.
\colorbox{scolor}{\textbf{SC7: Generator:}} uses MDM~\cite{tevet2023human} to generate a text-conditioned corrective transition from the user's current movement state toward the grounded target pose, rendering it in local or global mode depending on the error scope.

\noindent\textbf{\colorbox{docolor}{DO4}}~{\bfseries Preserve practice continuity through low-friction interaction.}
To address \textbf{\colorbox{fcolor}{FF4}}, the system should minimize interruptions caused by interface operations and attention switching.
This motivates a low-friction coaching mode that combines voice-triggered commands with gesture-assisted control, keeps guidance lightweight and contextually timed, and supports smooth resumption and progression between movements while reducing disruptions to the learner’s practice rhythm.
Participants explicitly valued uninterrupted practice flow, e.g., \textit{``When I follow videos, I keep pausing and rewinding, and it breaks the whole flow''} (FP9).

Shared voice and gesture controls support this objective across the three agents:
\colorbox{scolor}{\textbf{SC8: Voice Control:}} enables coarse-grained control via voice, such as mode switching (e.g., ``Teach me a gentle upper-body mobility routine''), and play/pause control for the learner’s motion and the instructional motion.
\colorbox{scolor}{\textbf{SC9: Gesture Control:}} enables fine-grained control using the ``crystal ball,'' such as translating/rotating/scaling the visualizations of the learner motion and the instructional animation, and adjusting playback speed.

\begin{figure*}[tbp]
  \centering
  \includegraphics[width=\textwidth]{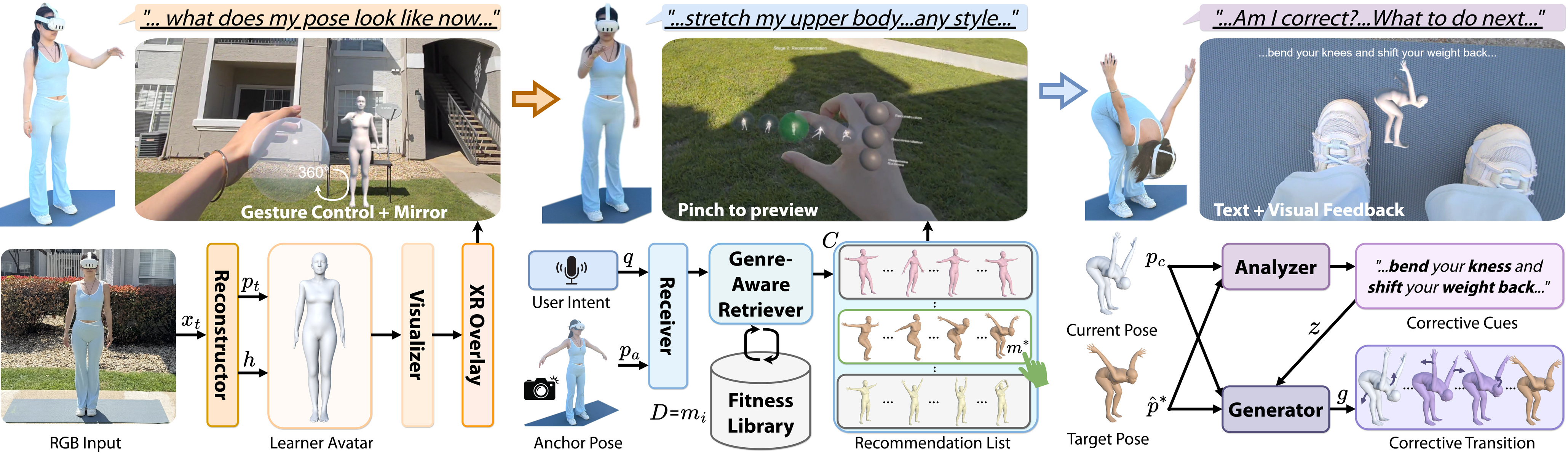}

  \makebox[\textwidth][c]{%
    \makebox[0.333\textwidth][c]{(a) Reconstruction}%
    \makebox[0.333\textwidth][c]{(b) Recommendation}%
    \makebox[0.333\textwidth][c]{(c) Responsive Guidance}%
  }
    \par\vspace{-3pt}
  \caption{Overview of R$^3$Coach's multi-agent system. Reconstruction recovers and visualizes the learner's motion, Recommendation retrieves candidate movements from the learner's intent and anchor pose, and Responsive Guidance generates grounded corrective cues and transitions.}
  \Description{A system diagram pairs three agents' component connections with examples of their use in extended reality. Across the top, arrows connect self-inspection, movement preview, and corrective feedback. Below, (a) camera input feeds Reconstructor, whose pose and body-feature outputs define a learner avatar; Visualizer passes the avatar to the extended-reality overlay with crystal-ball and mirror controls. (b) Spoken intent and an anchor pose feed Receiver, followed by the genre-aware Retriever. Two-way arrows connect Retriever and Fitness Library; the output is a list of movement sequences, with one selected for preview. (c) The current and target poses both feed Analyzer and Generator. Analyzer produces a corrective text cue that also feeds Generator, which outputs a sequence of intermediate poses leading toward the target.}
    \par\vspace{-15pt}
  \label{fig:overview-pipeline}
\end{figure*}

\section{Method}
\subsection{Reconstruction Agent}
\subsubsection{Agent Behavior}
The learner performs in front of a commodity webcam while R$^3$Coach reconstructs the current movement state from the live RGB stream $x_t$:
\begin{equation}
   (p_t, h) = f_{\text{rec}}(x_t). 
\end{equation}
Here, $p_t$ denotes the learner's current 3D pose, and $h$ denotes user features in SMPL form, including body shape and gender. The system then passes $p_t$ and $h$ to \textit{Visualizer}, which binds them to a learner-avatar state and renders that avatar as an XR overlay in front of the learner. The learner can rotate this avatar with the crystal ball, move it into a face-to-face orientation, and switch to mirror mode for left-right-aligned inspection. These interactions let the learner inspect the current movement from multiple viewpoints before recommendation or correction begins.

\begin{figure*}[tbp]
  \centering
  \subfloat[]{\includegraphics[width=0.46\textwidth]{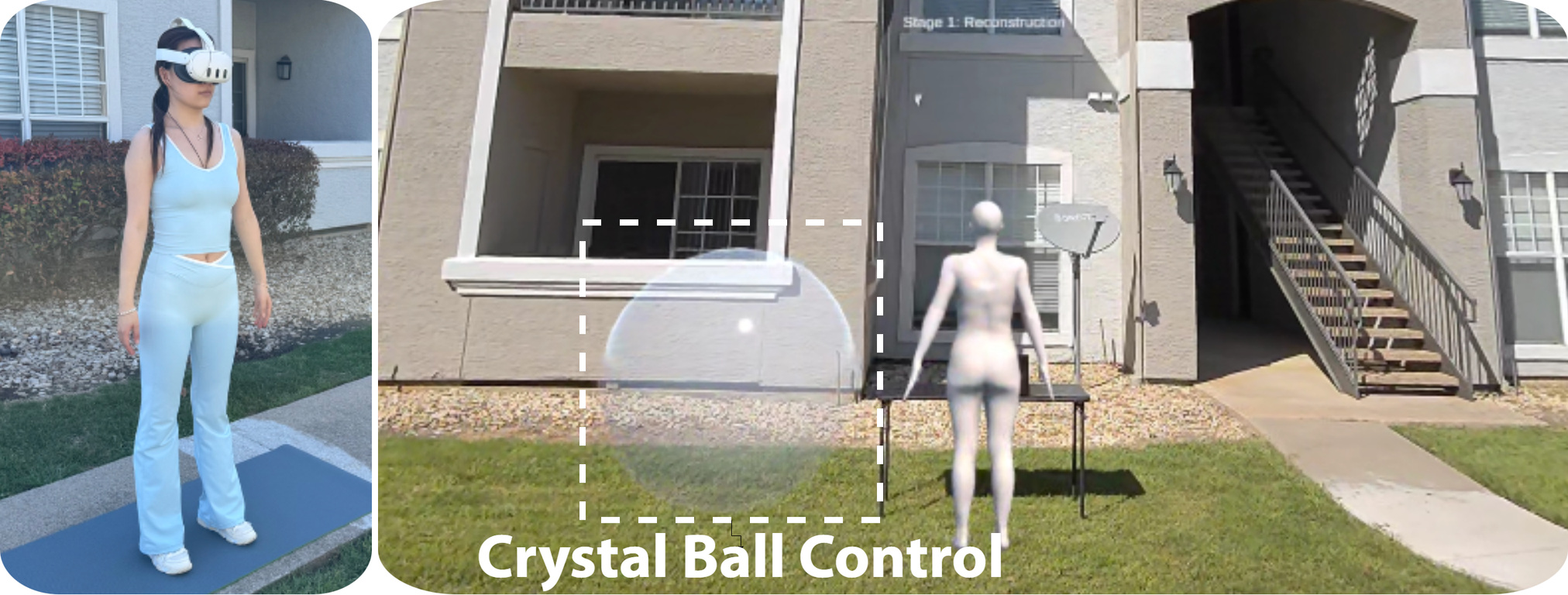}}
  \hspace{0.01\textwidth}
  \subfloat[]{\includegraphics[width=0.46\textwidth]{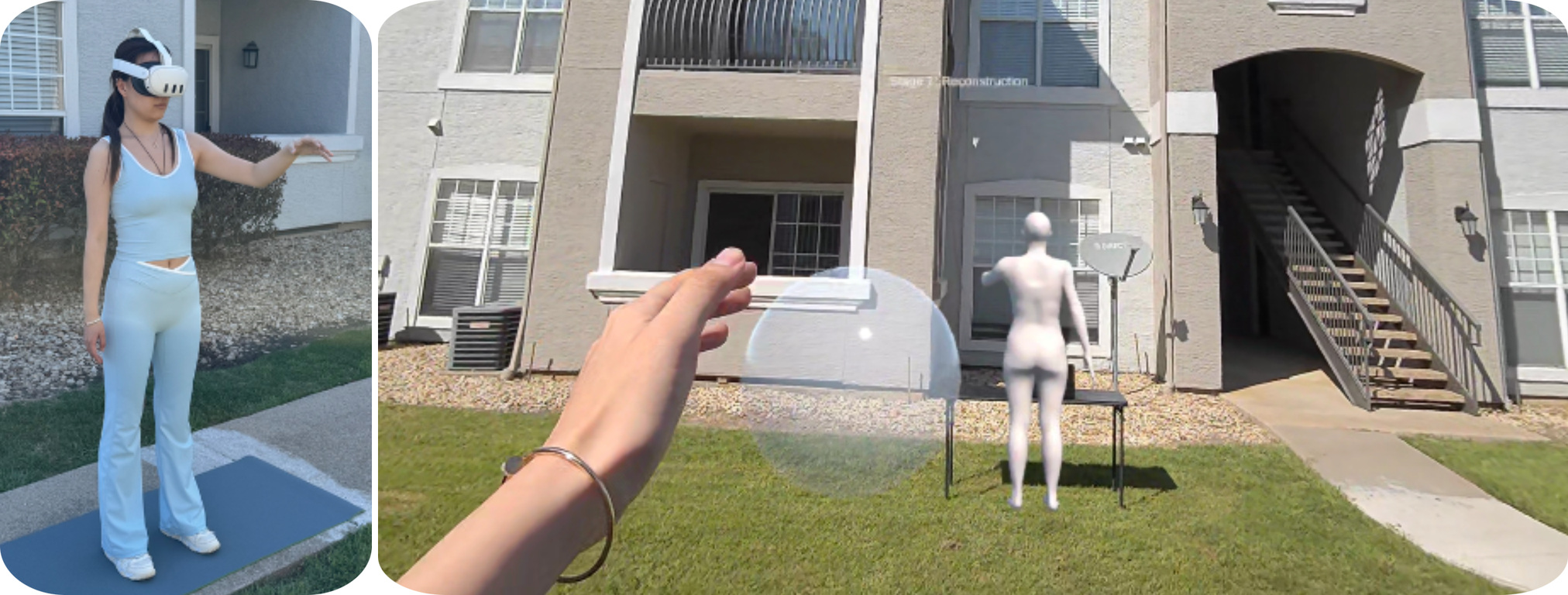}}\\[-10pt]
  \subfloat[]{\includegraphics[width=0.46\textwidth]{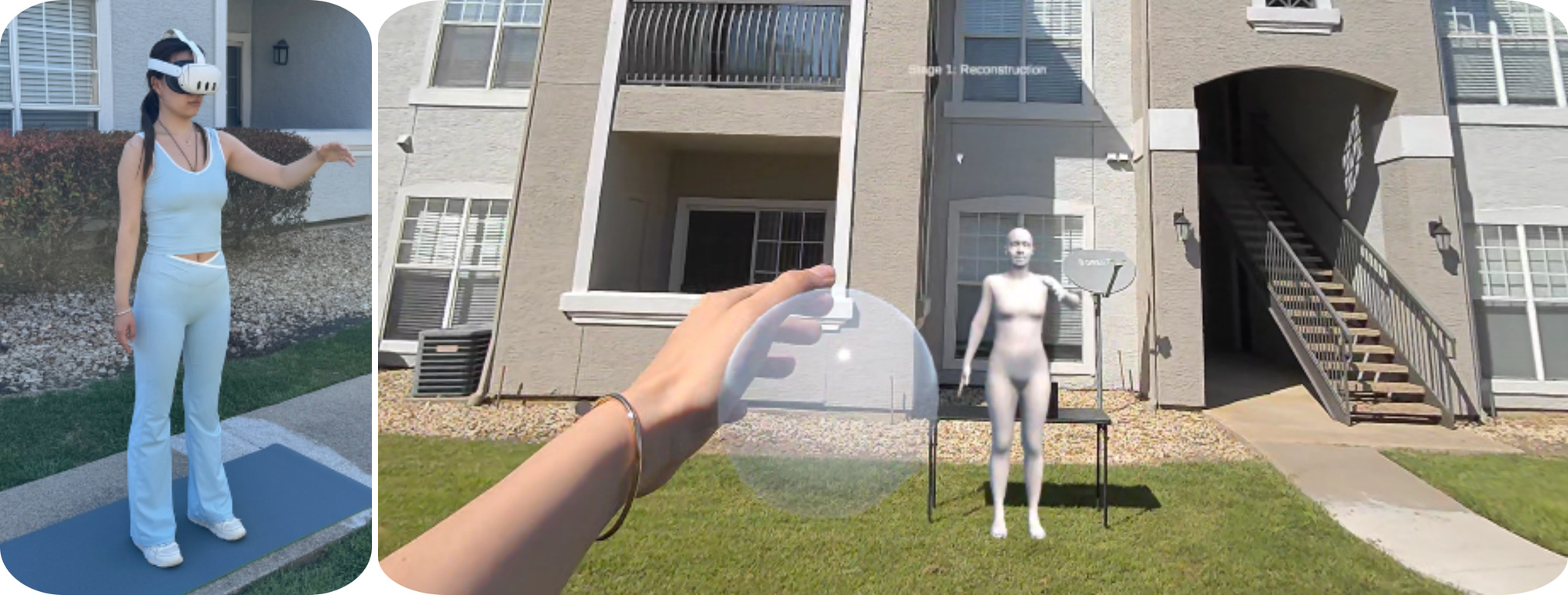}}
  \hspace{0.01\textwidth}
  \subfloat[]{\includegraphics[width=0.46\textwidth]{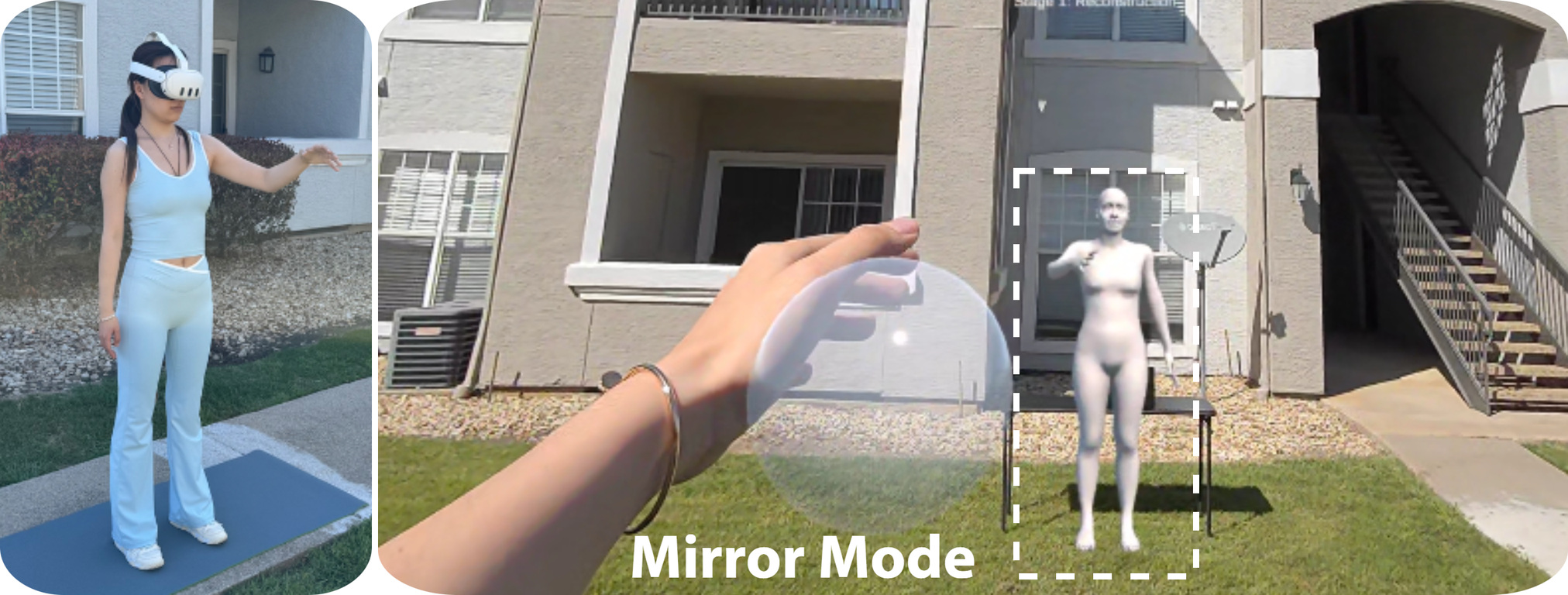}}
  \par\vspace{-5pt}
  \caption{User interaction with the Reconstruction agent. (a) A body-matched avatar visualizes the learner's reconstructed motion in XR. (b) The learner rotates the avatar using the crystal ball. (c) Face-to-face viewing supports direct comparison. (d) Mirror mode supports left-right-aligned self-inspection.}
  \par\vspace{-10pt}
  \Description{Four paired photographs and headset views show avatar inspection through the Reconstruction agent. Each panel places the learner on the left and the corresponding view of the outdoor practice space on the right. (a) A rear-facing avatar stands beside a translucent sphere highlighted as the crystal-ball control. (b) The learner reaches toward the sphere while raising one arm. (c) The avatar now faces the learner. (d) A dashed box highlights the front-facing avatar in mirror mode; its raised arm appears on the opposite side of the image from the raised arm in panel (c).}
  \label{fig:stage1-system}
\end{figure*}

The resulting avatar serves two roles: it gives the learner in-situ self-awareness, and it provides the shared body representation used by the other agents for starting-state grounding, target-pose alignment, and correction rendering. Figure~\ref{fig:stage1-system} illustrates this reconstruction workflow and the associated self-visualization interactions.

\subsubsection{Algorithmic Realization}
\ssection{Reconstructor.}
\textit{Reconstructor} maps each live RGB observation $x_t$ to the learner's current pose $p_t$ and SMPL-form user feature $h$. We instantiate this module with SAT-HMR~\cite{Su_2025_CVPR}, a real-time human mesh recovery pipeline that estimates a 3D body state from a commodity webcam without markers or worn sensors. In this output, $p_t$ provides the time-varying pose signal shared across agents, while $h$ captures relatively stable user properties such as body shape and gender for avatar instantiation and motion grounding. This design lets R$^3$Coach maintain a common body representation across the system.

\ssection{Visualizer.}
\textit{Visualizer} turns $(p_t, h)$ into an inspectable learner avatar in XR. It binds the reconstructed pose to the user-specific body model, applies an avatar transform controlled by the crystal ball, and renders the result as an overlay that supports rotation, face-to-face alignment, and mirror-mode inspection. Because the same spatial manipulation metaphor reappears later for expert avatars and corrective overlays, Visualizer not only helps the learner read the current body state but also establishes an interaction vocabulary that persists across the whole system.

\subsection{Recommendation Agent}
\subsubsection{Agent Behavior}
Learners can trigger pose capture from any self-chosen posture using a user-defined voice keyword (``snap'' in our studies). The system freezes the current learner-avatar state and stores its pose as an anchor pose $p_a$. The same voice interface captures the learner's spoken request $q_{\text{raw}}$. A shared lightweight router determines the request type $r \in \{\texttt{recommend}, \texttt{correct}\}$ and directs it to the corresponding agent. When $r = \texttt{recommend}$, \textit{Receiver} converts the anchor pose $p_a$ and spoken request into a retrieval-ready text query $q$:
\begin{equation}
q = f_{\text{recv}}(p_a, q_{\text{raw}}),
\end{equation}
R$^3$Coach then retrieves candidate movements from the fitness library:
\begin{equation}
C = f_{\text{ret}}(q, D).
\end{equation}
Here, $D = \{m_i\}$ denotes the fitness library, where each movement clip $m_i = \{p_{i,1}, \dots, p_{i,L_i}\}$ is represented as a sequence of poses, and $C = \{m_{i_1}, \dots, m_{i_K}\}$ denotes the top-$K$ retrieved candidates. The system renders these candidates as previewable expert avatars in XR, allowing the learner to compare their starts and motion trajectories before selecting a target movement $m^*$ for practice.

\begin{figure*}[tbp]
  \centering
  \subfloat[]{\includegraphics[width=0.46\textwidth]{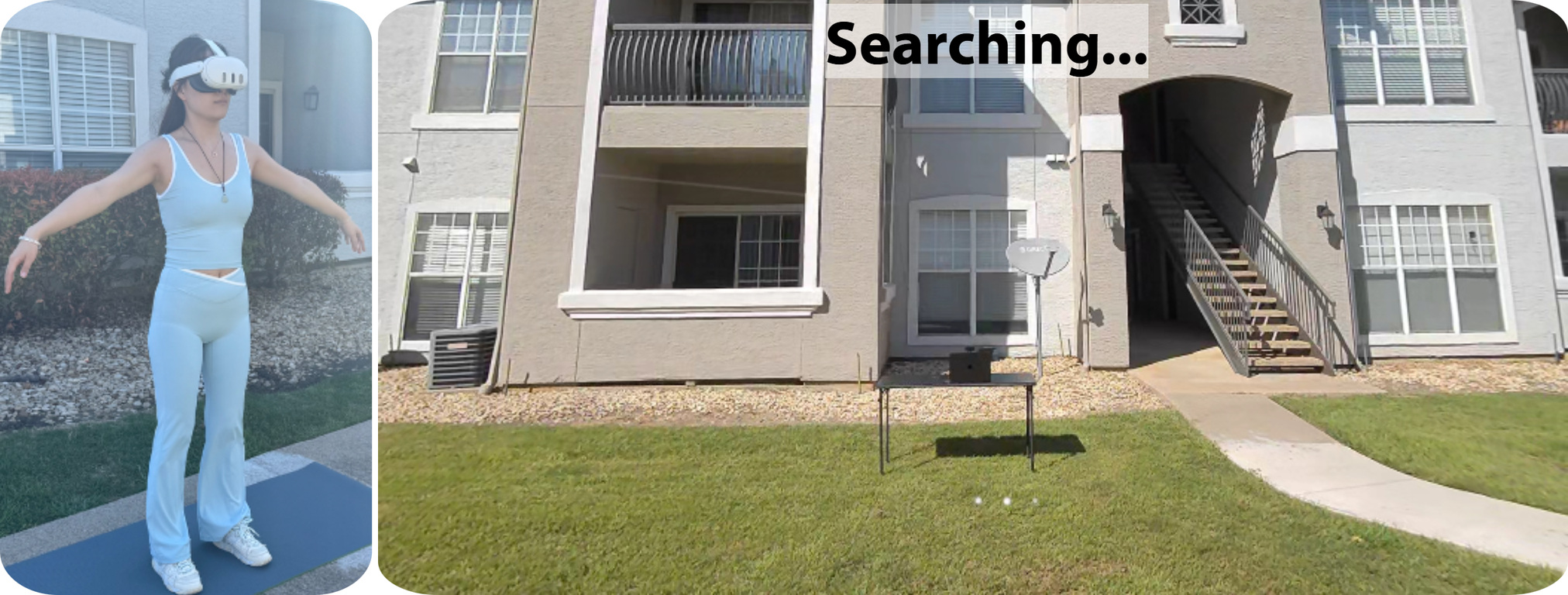}}
  \hspace{0.01\textwidth}
  \subfloat[]{\includegraphics[width=0.46\textwidth]{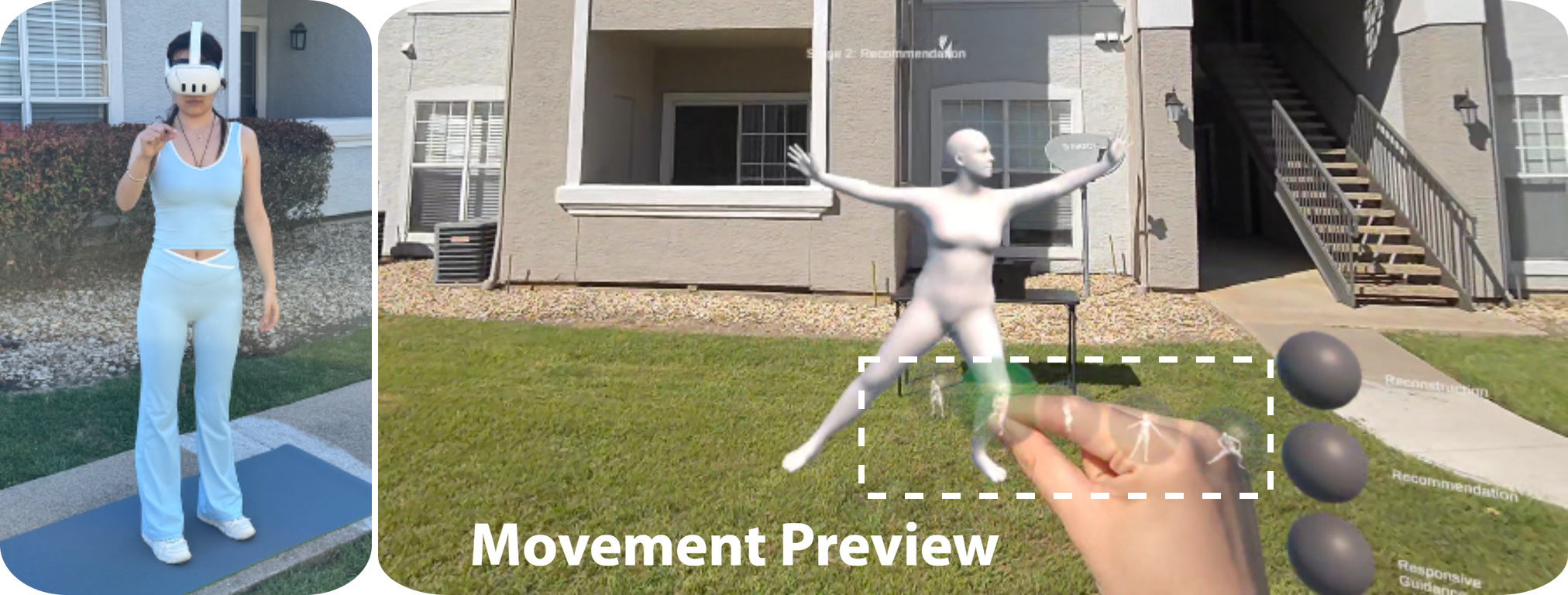}}\\[-10pt]
  \subfloat[]{\includegraphics[width=0.46\textwidth]{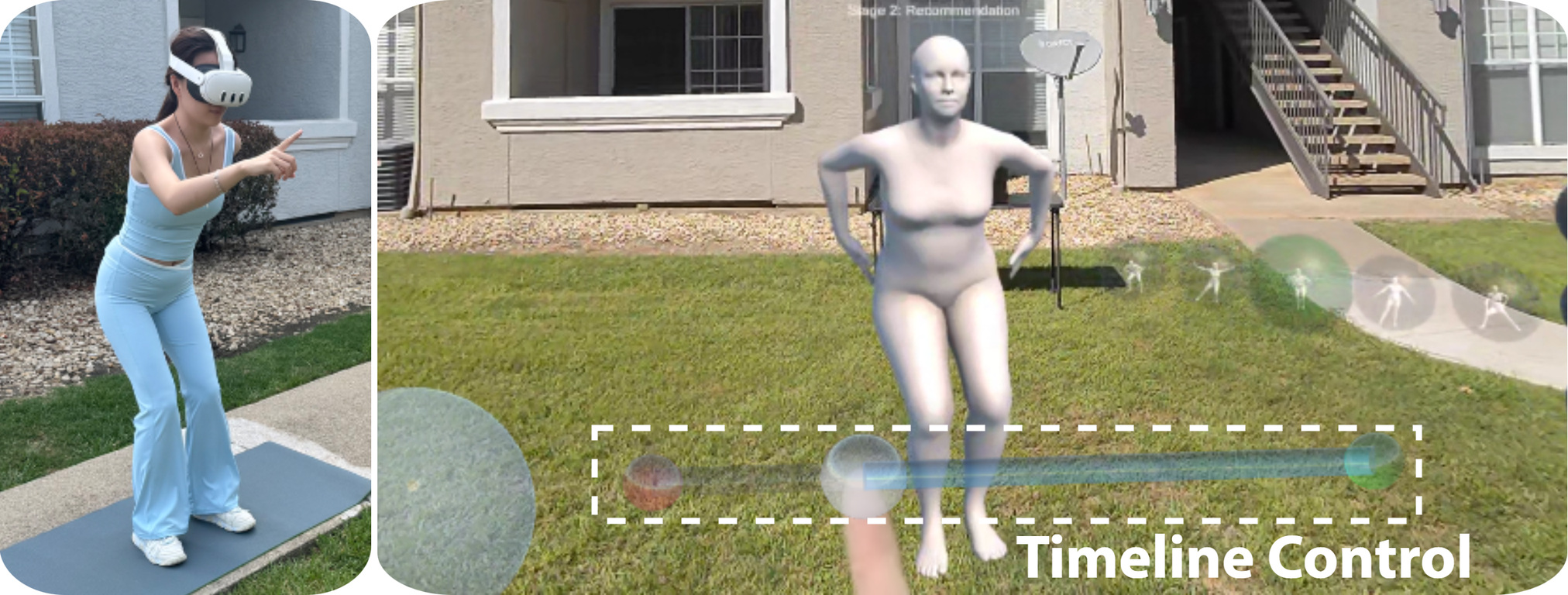}}
  \hspace{0.01\textwidth}
  \subfloat[]{\includegraphics[width=0.46\textwidth]{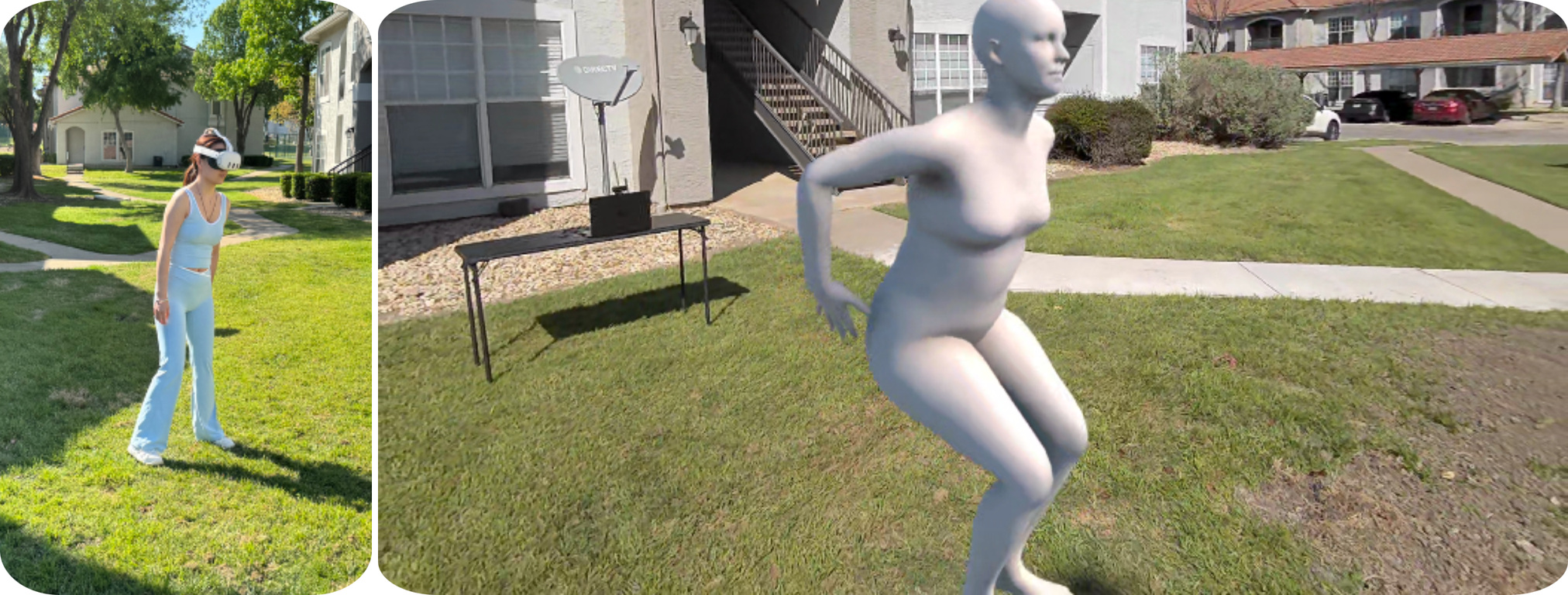}}
  \par\vspace{-5pt}
  \caption{User interaction with the Recommendation agent. (a) The learner uses voice control to capture an anchor pose, initiating movement retrieval. (b) The learner uses pinch gestures to preview candidate movements and select one target movement to learn. (c) The learner controls playback of the movement clip by touching the playback slider with a finger. (d) The learner walks around in the physical space to observe and learn the selected movement.}
  \par\vspace{-10pt}
  \Description{Four paired photographs and headset views show movement selection and inspection with the Recommendation agent. (a) The learner holds an open-arm pose while the headset view displays a searching status. (b) A pinch gesture selects among small movement thumbnails, with a full-body expert avatar previewed above them and three agent-selection controls at the right. (c) A dashed box highlights the horizontal playback slider beneath the avatar; the learner touches its spherical handle. (d) The learner has approached the avatar, whose bent-knee pose now fills much of the headset view and can be inspected from the side.}
  \label{fig:stage2-system}
\end{figure*}

The agent grounds its recommendations in both the learner’s current body state and stated goal through the text query $q$ produced by Receiver. By translating the anchor pose $p_a$ and spoken request $q_{\text{raw}}$ into a unified textual description, Receiver lets Retriever search for movements that align with the learner's described starting state and intended practice goal. In the interface, the learner uses the same voice-triggered channel to trigger ``snap,'' then uses pinch gestures to switch among candidates, scrub a progress bar to play or pause a sequence, and walk closer to inspect details from nearby viewpoints without leaving the practice space. Figure~\ref{fig:stage2-system} shows how recommendation combines anchor-pose capture, candidate browsing, playback control, and close-up inspection.

\subsubsection{Algorithmic Realization}
\ssection{Receiver.}
\textit{Receiver} converts the captured anchor pose $p_a$ and raw utterance $q_{\text{raw}}$ into a retrieval-ready text query $q$. It uses Gemini 3.1 Pro to interpret three rendered views of $p_a$ together with the transcribed request and produce a query describing the learner's starting pose, requested body focus, training goal, movement style, and any stated exercise genre. For example, after the learner opens both arms and says ``snap'' to store the current pose as $p_a$, the request ``I want to stretch my upper body, and I'm open to any style'' yields a query such as ``From an open-arm standing pose, find an upper-body stretching movement in any style.'' This design keeps recommendation low-friction while exposing the textual cues that retrieval needs.

\ssection{Fitness Library.}
The fitness library $D$ combines two sources of 3D motion: motion-captured data and motions reconstructed through human mesh recovery (HMR). It contains 2,770 clips totaling 12.3 hours across five categories: yoga, Tai chi, Pilates, Baduanjin, and mobility exercises. For the motion-captured component, we retained 4.7 hours of motion data at 30 fps from MOYO~\cite{tripathi2023ipman}, the latest publicly available 3D motion-captured dataset of yoga poses. The HMR component contributes 7.6 hours of retained motion data reconstructed from manually selected instructional videos from YouTube, TikTok, and Instagram. We selected videos with unobstructed full-body visibility, continuous shots, and limited camera movement. We applied PromptHMR~\cite{wang2025prompthmr} to each complete video to reconstruct a continuous 3D SMPL motion sequence. We aligned the reconstructed motions with the MOYO data in origin, ground plane, and coordinate system, merged the two sources, and augmented the combined motion data using StableMotion~\cite{mu2025stablemotion}. 

\ssection{Clip Preparation and Annotation.}
We segmented the augmented motion sequences into 16-second clips and then performed data cleaning and manual screening. Each retained clip was stored as a movement $m_i$ in $D$. To make these clips easier to retrieve from the learner's perspective, we invited five fitness-training experts to annotate the retained clips with four receiver-aligned semantic fields: movement type, primary body focus, motion variation, and exercise benefit. Each clip received two independent annotations, and disagreements were resolved through expert discussion. These annotations align the library with the text queries that Receiver produces from anchor poses and spoken requests, allowing Retriever to match motion clips through textual descriptions of what learners want to practice and how each clip is characterized. We chose a 16-second window because it captures a complete, teachable micro-sequence while keeping a consistent temporal unit for retrieval and comparison across categories. We defer implementation details of data cleaning, motion extraction, and normalization to the supplementary material.

\ssection{Retriever.}
\textit{Retriever} is a genre-aware text-to-3D-motion retriever that ranks candidate movements from the text query $q$ produced by Receiver. R$^3$Coach uses five lightweight genre-specific text retrievers self-trained on the Fitness Library for low-latency response, one for each low-intensity fitness category. We defer the model architecture and training strategy to the supplementary material. Given $q$, each retriever encodes the query and ranks clips in its genre by matching the query embedding against cached motion embeddings. The number of returned sequences is configurable; in our studies, we set $K{=}5$. If the learner specifies one genre, the system directly returns that retriever's top-$K$ candidates. If the learner does not specify a genre, the system merges candidate lists from all five retrievers and keeps the global top-$K$ by score. If the learner specifies multiple genres, the system first preserves the top-ranked candidate from each requested genre and then fills the remaining slots by overall score.

\subsection{Responsive Guidance Agent}
\subsubsection{Agent Behavior}
Responsive guidance begins after the learner has selected a target movement $m^*$ and started practicing it. To request correction, the learner reuses the same voice-triggered capture mechanism introduced in Recommendation. Saying ``snap'' freezes the current learner-avatar state and stores its pose as $p_c$. The shared router identifies the correction request ($r = \texttt{correct}$) and directs it to the Responsive Guidance agent. R$^3$Coach then grounds this pose within the selected movement and routes it through \textit{Analyzer}, which identifies the target pose $\hat{p}^*$ within $m^*$ that the learner is most likely trying to reach and computes a threshold-based 3D keypoint discrepancy check:
\begin{equation}
e_j = \|p_{c,j} - \hat{p}^*_{j}\|_2.
\end{equation}
R$^3$Coach then aggregates these joint-wise errors within six body regions and computes a mean score for each region. If no joint-group mean exceeds its mean threshold, the system simply returns brief encouraging feedback such as ``You did an excellent job'' and does not invoke further correction. Otherwise, Analyzer identifies the violating joints within the triggered group(s), denoted by $\mathcal{J}_{\text{err}}$, and the system generates corrective guidance in two steps:
\begin{align}
z &= f_{\text{ana}}(p_c, \hat{p}^*, \mathcal{J}_{\text{err}}),\\
g &= f_{\text{gen}}(p_c, \hat{p}^*, z, h).
\end{align}
Here, $p_{c,j}$ and $\hat{p}^*_{j}$ denote the aligned learner and target 3D keypoints for joint $j$, $\delta_j$ denotes its acceptance threshold, $\mathcal{J}_{\text{err}}$ denotes the set of joints within the triggered group(s) whose positional errors exceed their per-joint thresholds, $z$ denotes the text-to-motion-friendly corrective cue returned when further correction is needed, and $g$ denotes the generated corrective animation.

\begin{figure*}[tbp]
  \centering
  \subfloat[]{\includegraphics[width=0.46\textwidth]{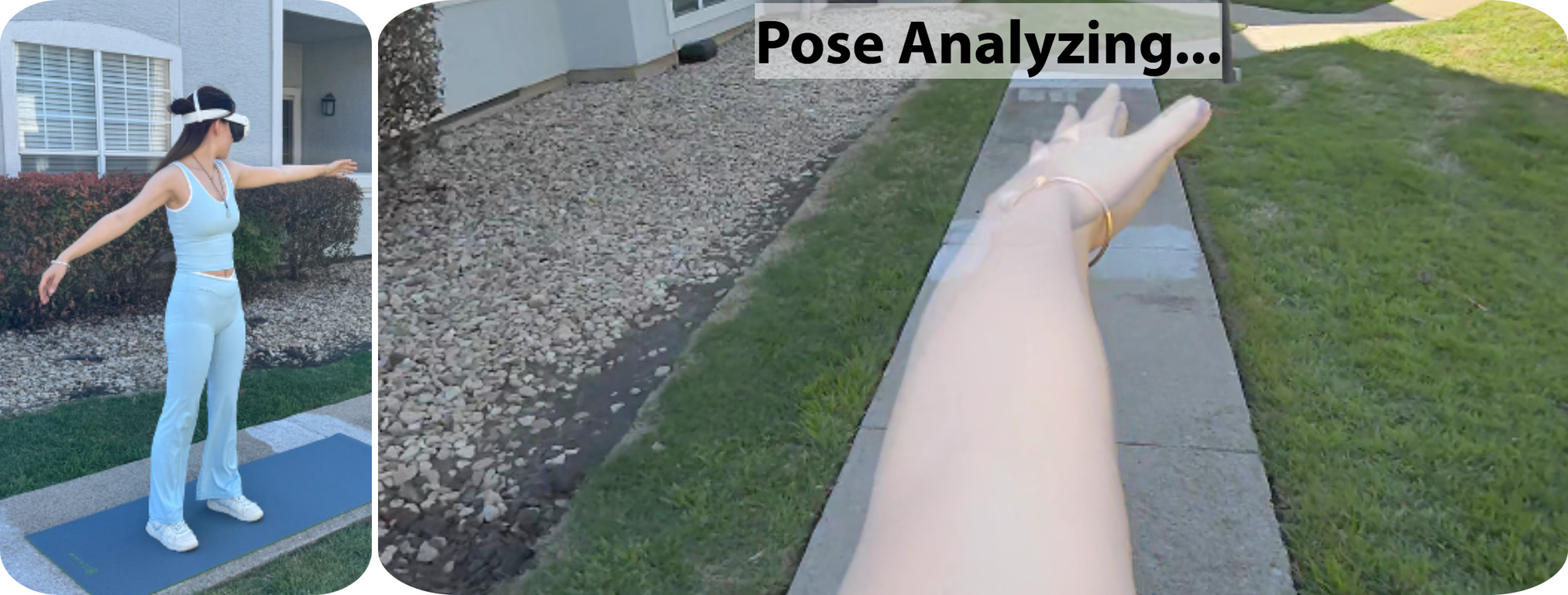}}
  \hspace{0.01\textwidth}
  \subfloat[]{\includegraphics[width=0.46\textwidth]{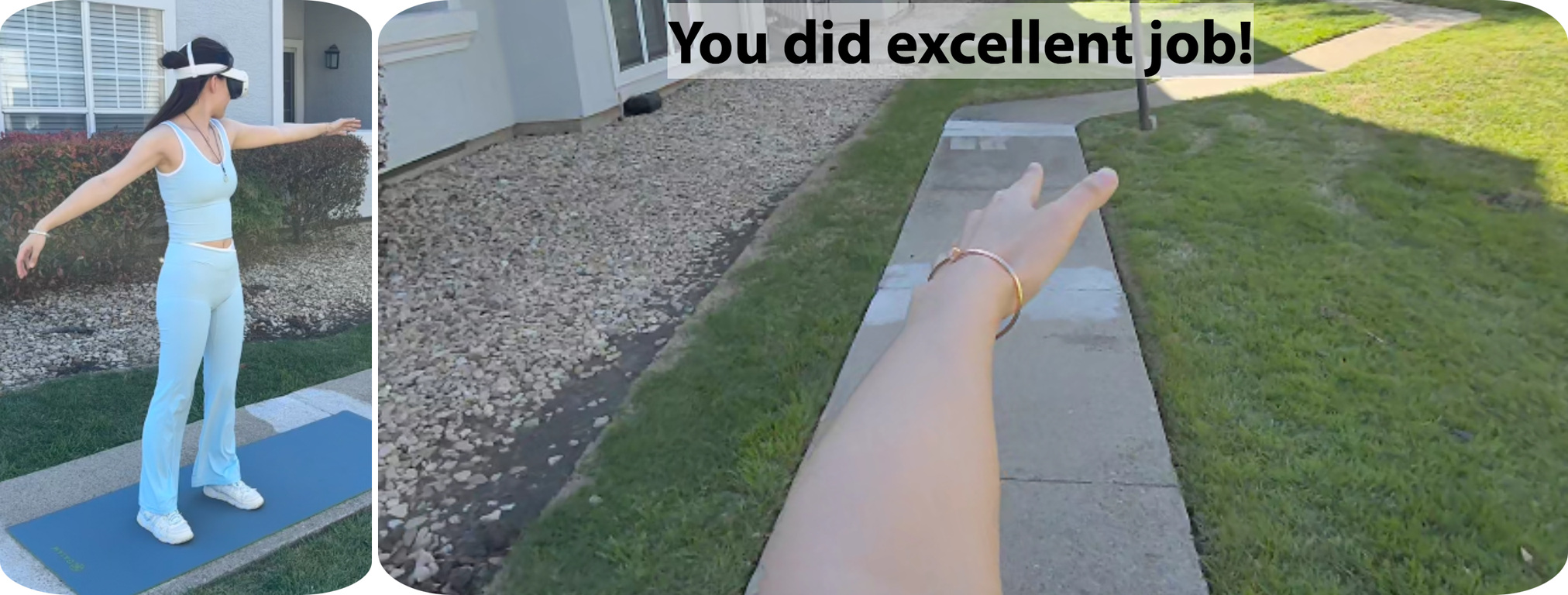}}\\[-10pt]
  \subfloat[]{\includegraphics[width=0.46\textwidth]{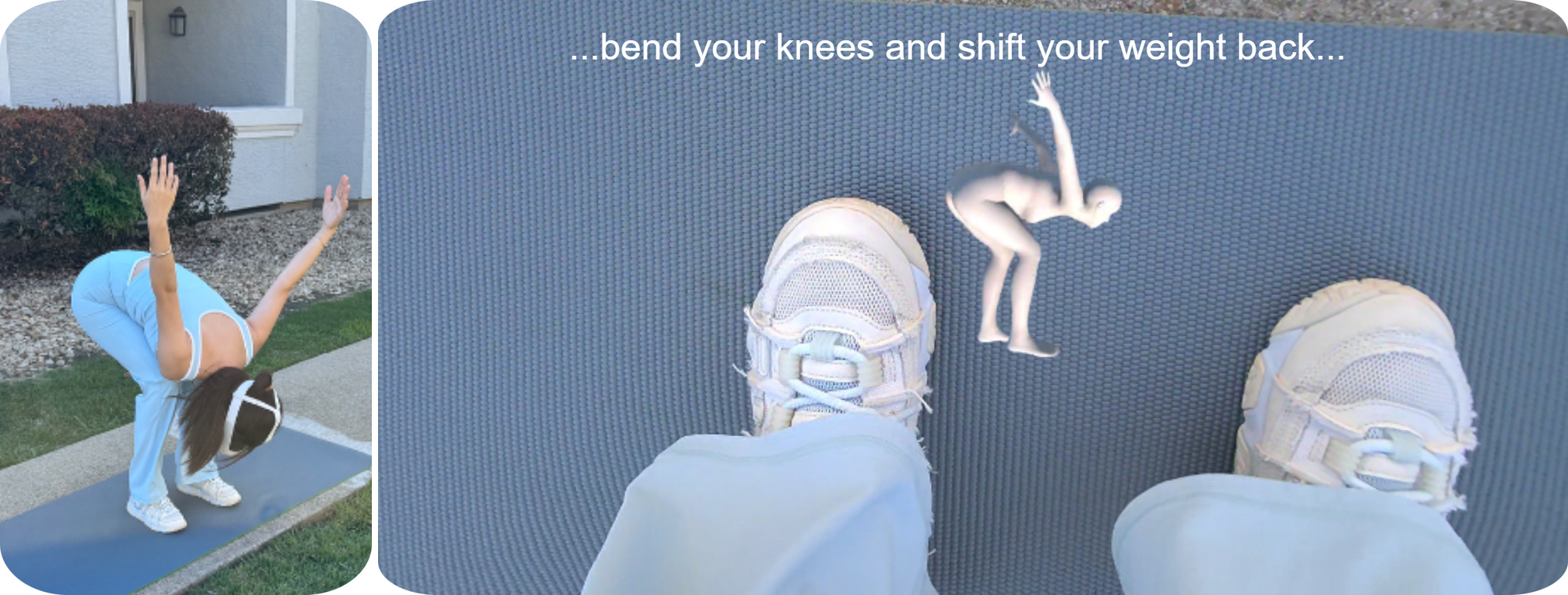}}
  \hspace{0.01\textwidth}
  \subfloat[]{\includegraphics[width=0.46\textwidth]{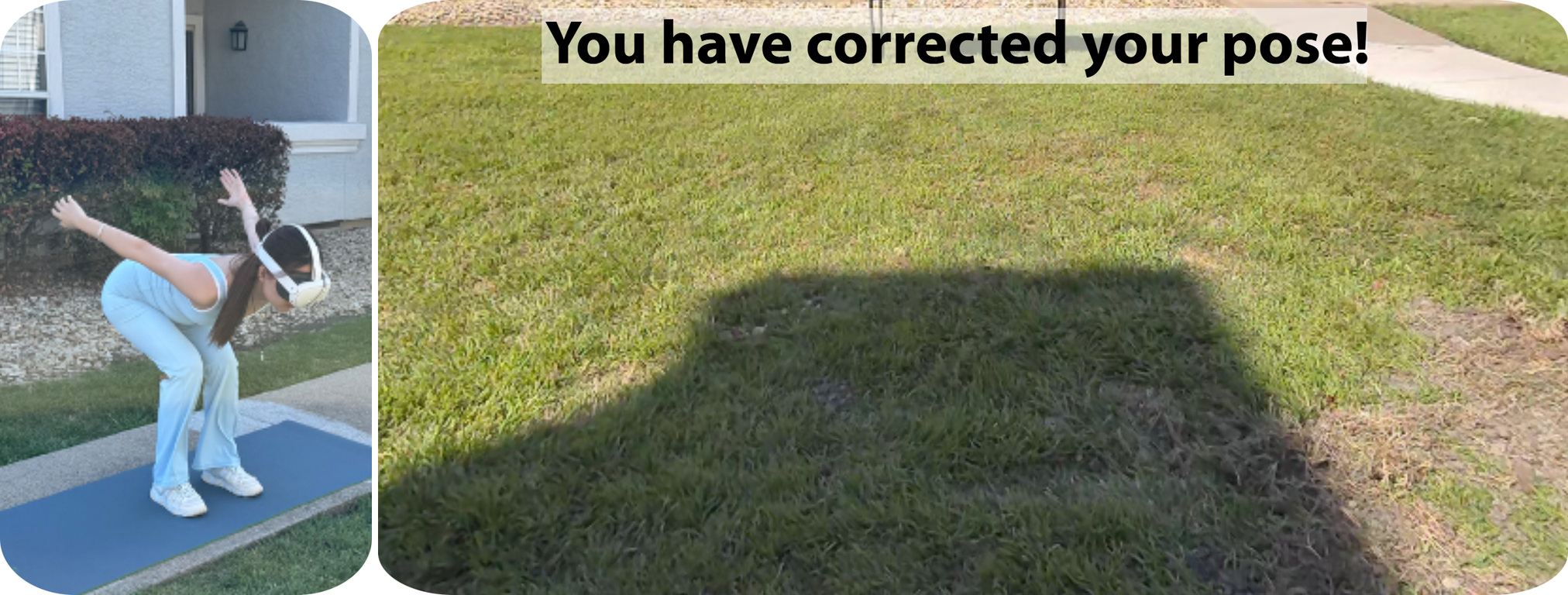}}
  \par\vspace{-5pt}
  \caption{User interaction with the Responsive Guidance agent. (a) The learner aligns their pose with the joint movements shown by embodied guidance in local mode, then requests a pose assessment. (b) When the assessed pose meets the target requirements, the system provides encouraging feedback. (c) The learner adjusts their movement by following the corrective cue and generated full-body transition presented in global mode. (d) After completing the movement practice, the learner requests pose assessment and receives positive feedback confirming the correction.}
  \par\vspace{-10pt}
  \Description{Four paired photographs and headset views show pose assessment and feedback from the Responsive Guidance agent. (a) The learner extends both arms while the headset view shows an analysis status above the visible forearm. (b) An encouraging success message appears while the learner maintains the open-arm pose. (c) The learner bends forward; a small full-body corrective avatar appears between the visible shoes, beneath a text cue to bend the knees and shift weight back. (d) The learner holds a bent-knee pose, and the headset view displays confirmation that the pose has been corrected.}
  \label{fig:stage3-system}
\end{figure*}

A yoga-chair pose correction scenario illustrates how the agent provides guidance. Because the learner cannot easily inspect the back-facing alignment of the pose, they say ``snap'' to freeze the current posture and then ask, ``Am I doing this pose correctly? What should I do next?'' Analyzer grounds this captured pose within the selected motion sequence for the yoga-chair pose, identifies the corresponding target pose, and checks the joint-group mean errors before locating violations across the knees, hips, and torso. It then uses Gemini 3.1 Pro to produce a text-to-motion-friendly corrective cue such as ``Bend your knees and shift your weight back.'' Generator then synthesizes a corrective transition toward the grounded target pose. Because this repair spans multiple joint groups rather than one local body region, R$^3$Coach presents it in global mode as a looped avatar in front of the learner with slow automatic rotation, making the full-body correction path legible. After the learner follows this repair and no joint-group mean exceeds its threshold, the system returns encouraging feedback. By contrast, when a learner practicing Baduanjin open-palm only needs to correct a hand-related joint, the system presents a local-mode transition anchored near the learner's current body position. Figure~\ref{fig:stage3-system} illustrates the local and global guidance modes and the encouraging feedback returned after successful correction.

\subsubsection{Algorithmic Realization}
\ssection{Analyzer.}
\textit{Analyzer} is a hybrid module that combines lightweight geometric checking with selective MLLM reasoning. It takes the learner's current pose $p_c$, the selected movement $m^*$, and the learner-specific body feature $h$ as input. After normalizing root position and rotation, Analyzer compares the captured pose with every frame of the selected movement and selects the most similar frame as the target pose $\hat{p}^*$. It then computes the Euclidean distance between corresponding learner and target 3D keypoints and averages these distances within each of six body regions. Analyzer first uses the joint-group mean score as a trigger. If no group mean exceeds its threshold, the system bypasses further correction and returns a short success message. If one or more group means exceed threshold, Analyzer identifies the violating joints within the triggered group(s). Gemini 3.1 Pro then interprets rendered views of the current and target poses together with a summary of these joint discrepancies to produce a text-to-motion-friendly cue $z$. The cue combines the required corrections into at most two body-level action phrases, such as ``bend your knees and shift your weight back.''

Analyzer infers the target pose from the snap-captured pose and the selected movement context, determines whether the violated joints are concentrated within one local body region or distributed across multiple joint groups, and then returns guidance that can be acted on immediately.

\ssection{Generator.}
\textit{Generator} runs only when Analyzer determines that further correction is needed. It takes the learner's current pose $p_c$, the grounded target pose $\hat{p}^*$, the corrective text cue $z$, and the user feature $h$ as conditioning input, and synthesizes a short corrective transition $g$. The transition shows the adjustment needed to move from the learner's current pose toward the target pose. We instantiate Generator with Motion Diffusion Model (MDM)~\cite{tevet2023human} and use motion inpainting~\cite{yang2026flowerdance,yang2026flashmotion} to produce a text-conditioned in-between motion from the learner's current pose toward the grounded target pose.

R$^3$Coach uses a single generator for both local and global guidance. In local mode, the system renders the generated transition near the learner's current body position so that the missing adjustment is easy to follow in place. In global mode, the same transition is rendered as a looped full-body repair animation in front of the learner, which is especially useful when the correction spans multiple joint groups and benefits from slow automatic rotation. These two modes differ in rendering and correction scope rather than in the underlying generation model.

\section{Evaluation}

\subsection{Study 1: Comparison Study}
\subsubsection{Participants and Design}
We recruited 24 novice learners for Study~1. They were adults with no coaching experience and limited formal training in the target activity categories (age: $M{=}26.54$ years, $SD{=}5.29$; weekly low-intensity exercise frequency: $M{=}2.17$ sessions, $SD{=}1.52$). Six reported prior XR experience ($M{=}13.50$ months, $SD{=}7.48$). We used a within-subject design with three conditions: \textit{Video}, \textit{AR-video}, and \textit{R$^3$Coach}. In the two baseline conditions, participants practiced with a full-length mirror for posture checking. We counterbalanced condition order with a Latin square. We used six goal--target pairs covering beginner poses across the five low-intensity activity categories. Each practice goal specified a named pose within an exercise category and the posture requirements for that pose. For a given goal, all conditions shared the same target-pose requirements and evaluation reference, while instructional examples and movements used to reach the pose could differ. The specific reference recordings used for evaluation were held out from the retrieval library. Participants could practice with other examples of the same pose. Each participant completed three tasks, one per condition. Pair-to-condition assignments were counterbalanced across the 24 participants, so each pair appeared four times in each condition.

\subsubsection{Apparatus}
\begin{figure}[tbp]
  \centering
  \includegraphics[width=\linewidth]{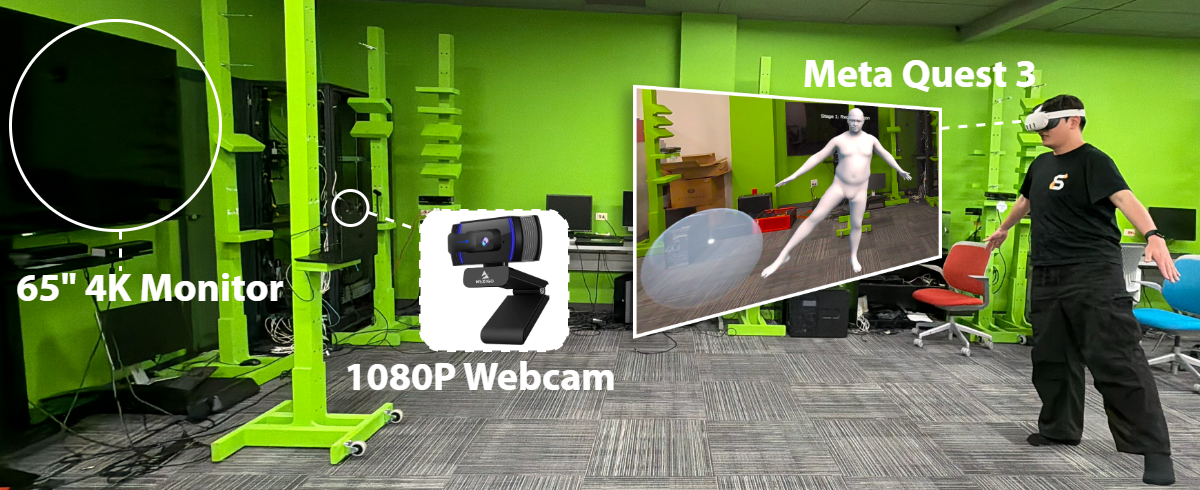}
    \par\vspace{-7pt}
  \caption{Study~1 setup with a 65-inch monitor, webcam, and Meta Quest.}
  \Description{An annotated photograph shows a headset-wearing learner practicing in an indoor study space. The learner stands at the right with arms extended and feet apart, facing equipment on the left. Callouts identify a 65-inch 4K monitor, a 1080p webcam with an enlarged product inset, and the Meta Quest 3 headset. A central headset-view inset shows the reconstructed full-body learner avatar and the translucent crystal-ball control overlaid on the room.}
  \label{fig:study1_setup}
    \par\vspace{-10pt}
\end{figure}

For the \textit{R$^3$Coach} condition, our apparatus included a NexiGo N930AF 1080P webcam, a Meta Quest 3 headset, a MacBook Pro with an M4 Pro chip and 24 GB unified memory, and a remote inference server with one NVIDIA RTX 4090 GPU. The webcam captured the live RGB stream, the Quest 3 served as the XR display and interaction device, and the devices communicated with the backend over a shared local network. Figure~\ref{fig:study1_setup} shows the shared study space and the R$^3$Coach apparatus. In the \textit{Video} baseline, participants used the same MacBook Pro to browse a video streaming platform and watched the selected instructional content on a 65-inch 4K monitor. In the \textit{AR-video} baseline, they used the Meta Quest 3 and its built-in streaming-media app to browse and view the same type of instructional content in situ. For a fair comparison, both baseline conditions included a full-length mirror so participants could inspect their posture freely during practice.

\subsubsection{Runtime Performance}
In the Reconstruction agent, Reconstructor averaged 59 ms per update. In the Recommendation agent, Receiver, implemented with Gemini 3.1 Pro, averaged 3.22 s per request, and Retriever averaged 0.61 s per query. In the Responsive Guidance agent, Analyzer averaged 5.41 s per request, and Generator averaged 2.17 s to synthesize a 100-frame corrective sequence. These timings show that Reconstructor supported real-time motion reconstruction, while the Recommendation and Responsive Guidance agents provided on-demand responses with multi-second latencies.

\subsubsection{Procedure}
Each session began with consent, a background questionnaire, and a 5-minute tutorial. For each condition, participants first received the assigned practice goal specifying the pose to learn. In the \textit{Video} condition, they used the MacBook Pro to search a video streaming platform for tutorials demonstrating that pose, selected an instructional example, and practiced with standard playback controls while viewing the content on the 65-inch monitor. In the \textit{AR-video} condition, they used the Quest 3's built-in streaming-media app to follow the same search-and-selection procedure, but the chosen video was displayed in situ rather than on a conventional screen. Both baseline conditions also included a mirror for posture checking. In the \textit{R$^3$Coach} condition, participants used the full system to find an example of the specified pose and practice it with the system's guidance. The Recommendation agent used the \textit{Full Retriever} configuration. After choosing content in each condition, they practiced for 3 minutes and then performed and held the specified pose in one final attempt without assistance. After each condition, they completed a short post-condition questionnaire. At the end of the study, they completed a final preference form and participated in a 5-minute semi-structured interview about learning support and practice continuity. Each session lasted approximately 45 to 60 minutes.

\subsubsection{Measures}
We collected four measures. First, following VisMimic~\cite{cheng2025vismimic}, we computed \textbf{Final Motion Similarity} from a continuous segment of frames during each participant's final unassisted pose hold. We compared the reconstructed posture in each frame with the reference pose for the assigned goal using root-normalized L2 distance. This measure assessed posture matching throughout the hold, irrespective of the movement sequence used to reach it. We used the same reconstruction-based representation across all three conditions. Let $\mathcal{H}$ denote the frames in the holding segment, $p_t$ the learner's reconstructed posture at frame $t$, and $p^*$ the reference pose. For each pose, we remove the root joint's translation and rotation, yielding root-normalized joint positions $\tilde{p}_{t,j},\tilde{p}_j^* \in \mathbb{R}^3$. We define the pose distance at each frame as
\begin{equation}
d_{\text{pose}}(p_t, p^*) = \frac{1}{J}\sum_{j=1}^{J}\|\tilde{p}_{t,j} - \tilde{p}_j^*\|_2,
\end{equation}
where $J$ is the number of joints. We average these distances over the holding segment and convert the mean distance to one similarity score for the final attempt:
\begin{equation}
s_{\text{hold}} = \frac{1}{1 + \frac{1}{|\mathcal{H}|}\sum_{t\in\mathcal{H}} d_{\text{pose}}(p_t, p^*)}.
\end{equation}
Higher values indicate a closer average match to the reference pose during the holding segment. Second, we recorded \textbf{Interruption Count}: the total number of pauses, rewinds, manual searches, and explicit help requests during practice. Third, participants completed a post-condition Likert questionnaire with six author-created items aligned with our design objectives: ``I could understand my current body posture while practicing,'' ``I could quickly decide what movement to practice next,'' ``The system helped me understand how to correct my movement,'' ``I could stay in the flow of practice without frequent interruptions,'' ``Interacting with this condition felt low effort during movement,'' and ``Overall, this condition supported me well in learning the routine.'' We averaged the first, second, third, and sixth items into a composite \textbf{Closed-loop Learning Support Score}. The mean of the fourth and fifth items formed the \textbf{Practice Continuity Score}, capturing participants' perceived practice flow and ease of interaction during movement. Because both baselines included a physical mirror, we also inspected the first item separately as an exploratory measure of posture self-understanding. Fourth, we collected a final preference form and a post-study interview. The form asked which condition best supported learning overall, which best preserved practice continuity, and which participants would choose for home practice. The interview asked when participants felt most aware of their body state, what helped or hindered movement selection, and what disrupted or preserved practice continuity.

We analyzed the quantitative outcomes with Friedman tests, followed by Holm-corrected Wilcoxon signed-rank comparisons when the omnibus effect was significant. We report Kendall's $W$ as the omnibus effect size. We used the same procedure for the exploratory analysis of posture self-understanding.

\begin{figure}[tbp]
  \centering
  \includegraphics[width=\linewidth]{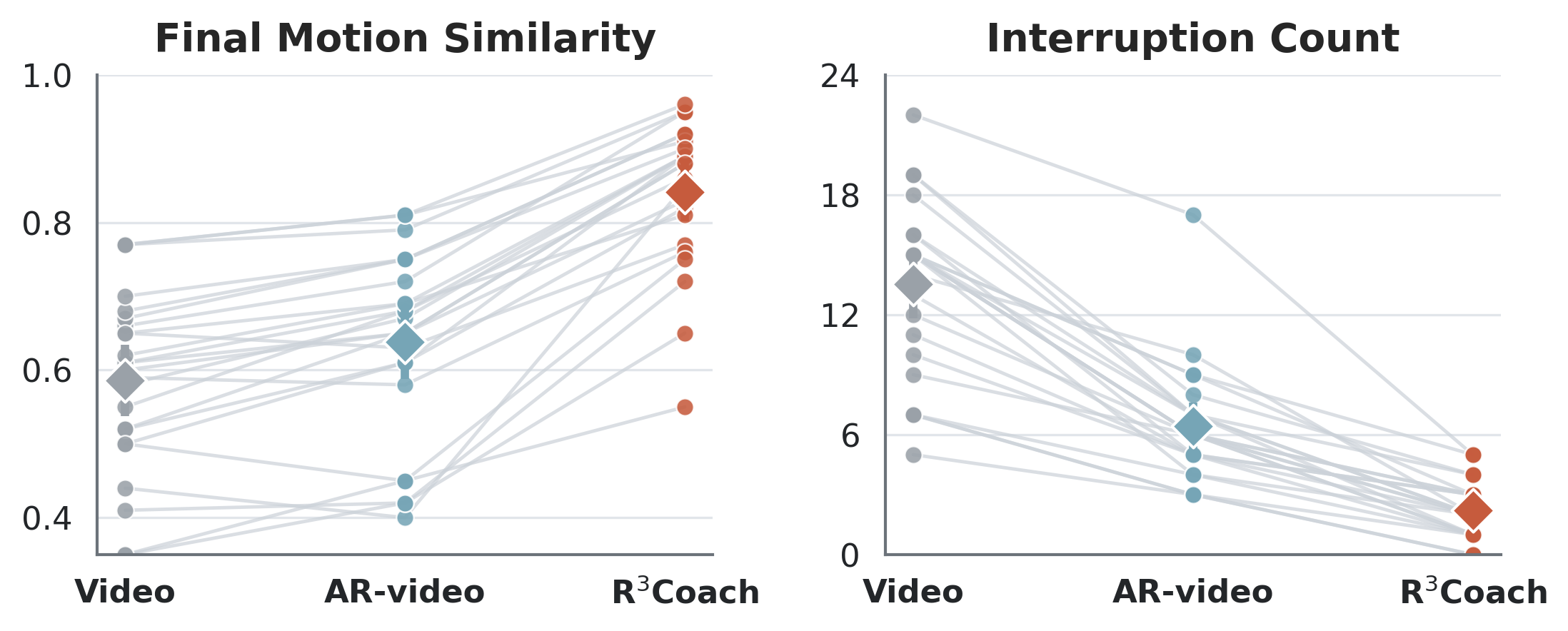}
      \par\vspace{-10pt}
  \caption{Study~1 behavioral outcomes. Lines connect participants, and diamonds show means with confidence intervals. \textit{R$^3$Coach} improved similarity of the final held posture and reduced interruptions relative to both baselines.}
  \Description{Two paired dot-and-line plots compare Study 1 behavioral outcomes across Video, AR-video, and R3Coach, from left to right. The left vertical axis shows unitless Final Motion Similarity, which measures the final held posture, with labeled ticks from 0.4 to 1.0; the right shows Interruption Count from 0 to 24. Circles represent participants, thin lines connect each participant's conditions, and diamonds mark means with approximate 95 percent confidence intervals calculated as the mean plus or minus 1.96 standard errors. Similarity values overlap substantially between the two baselines, then mostly rise for R3Coach. Interruption counts decline across the three conditions, with R3Coach values clustered between zero and five.}
  \label{fig:study1_core}
      \par\vspace{-10pt}
\end{figure}

\subsubsection{Results}
\textit{R$^3$Coach} yielded the highest Final Motion Similarity among the three conditions (\textit{Video}: $M{=}0.59$, $SD{=}0.12$; \textit{AR-video}: $M{=}0.64$, $SD{=}0.13$; \textit{R$^3$Coach}: $M{=}0.84$, $SD{=}0.10$). A Friedman test showed a significant effect of condition on final held-posture similarity ($\chi^2(2){=}41.33$, $p{<}.001$, $W{=}0.86$). Holm-corrected Wilcoxon signed-rank tests showed that \textit{R$^3$Coach} outperformed \textit{Video} and \textit{AR-video} (both $p{<}.001$), and \textit{AR-video} outperformed \textit{Video} ($p{<}.001$). \textit{R$^3$Coach} also produced the lowest Interruption Count (\textit{Video}: $M{=}13.54$, $SD{=}4.29$; \textit{AR-video}: $M{=}6.42$, $SD{=}2.93$; \textit{R$^3$Coach}: $M{=}2.21$, $SD{=}1.38$), with a significant effect of condition ($\chi^2(2){=}48.00$, $p{<}.001$, $W{=}1.00$); all pairwise comparisons remained significant after Holm correction (all $p{<}.001$). Figure~\ref{fig:study1_core} visualizes the same participant-level pattern: \textit{R$^3$Coach} improved similarity of the final held posture while reducing interruptions relative to both baselines.

Questionnaire results followed the same ordering. \textit{R$^3$Coach} received the highest Closed-loop Learning Support Score (\textit{Video}: $M{=}3.32$, $SD{=}0.33$; \textit{AR-video}: $M{=}4.27$, $SD{=}0.52$; \textit{R$^3$Coach}: $M{=}6.26$, $SD{=}0.39$), with a significant effect of condition ($\chi^2(2){=}48.00$, $p{<}.001$, $W{=}1.00$). It also received the highest Practice Continuity Score (\textit{Video}: $M{=}2.19$, $SD{=}0.55$; \textit{AR-video}: $M{=}3.92$, $SD{=}0.90$; \textit{R$^3$Coach}: $M{=}6.42$, $SD{=}0.43$), again with a significant effect of condition ($\chi^2(2){=}47.52$, $p{<}.001$, $W{=}0.99$). For both composites, all pairwise comparisons remained significant after Holm correction (all $p{<}.001$), showing a stable ordering of \textit{Video} $<$ \textit{AR-video} $<$ \textit{R$^3$Coach}.

\begin{figure*}[tbp]
  \centering
  
  \includegraphics[width=\textwidth]{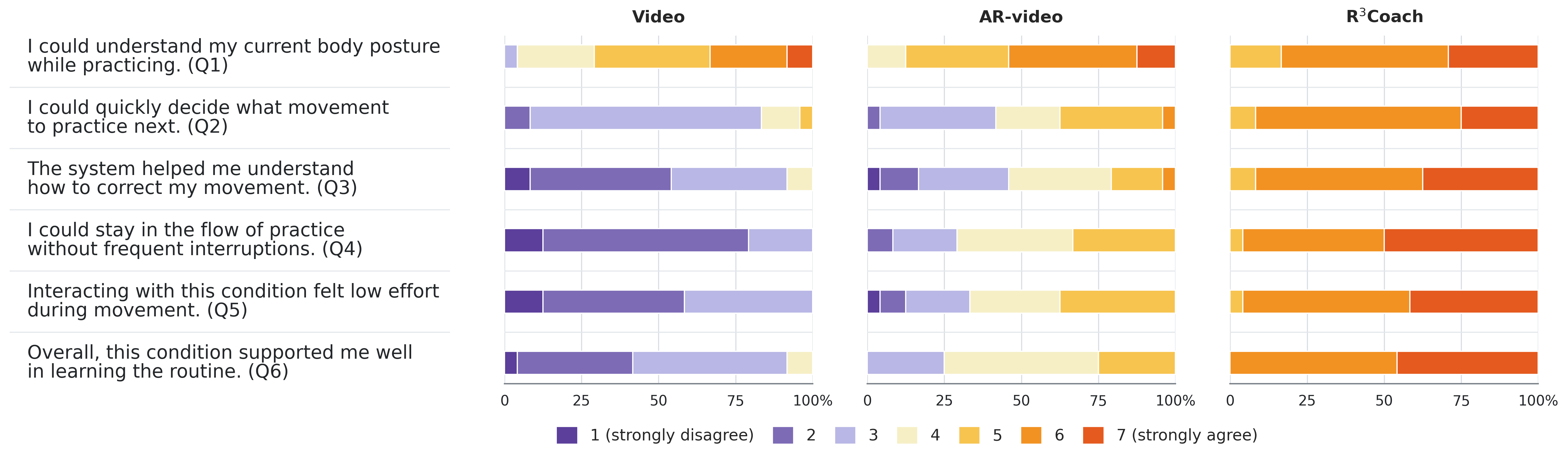}
      \par\vspace{-10pt}
  \caption{Distributions of seven-point Likert responses to Q1--Q6 in Study~1. Each row is one item and each column is one condition. Colored segments indicate the proportion of responses at each rating level. Responses under \textit{R$^3$Coach} shift toward more favorable ratings, especially on Q2--Q6.}
  \Description{Horizontal stacked bars compare Study 1 questionnaire responses in three columns: Video, AR-video, and R3Coach. Six rows cover posture understanding, choosing the next movement, understanding corrections, practice flow, interaction effort, and overall learning support. Each bar spans 0 to 100 percent of responses, with segments ordered from rating 1, strongly disagree, on the left to rating 7, strongly agree, on the right. R3Coach responses are concentrated at ratings 6 and 7, with no ratings below 5. Video responses favor ratings 1 to 3 on items 2 through 6, while AR-video responses are more mixed. Posture understanding receives comparatively favorable responses in all three conditions.}
  \label{fig:study1_likert}
      \par\vspace{-13pt}
\end{figure*}

At the item level, we refer to the six questionnaire items as Q1--Q6 in the order listed above. Q1 (posture self-understanding) also differed significantly across conditions, although with a smaller effect size (\textit{Video}: $M{=}5.08$, $SD{=}1.02$; \textit{AR-video}: $M{=}5.54$, $SD{=}0.88$; \textit{R$^3$Coach}: $M{=}6.13$, $SD{=}0.68$; $\chi^2(2){=}12.00$, $p{=}0.002$, $W{=}0.25$). Holm-corrected pairwise tests showed that \textit{R$^3$Coach} outperformed \textit{Video} ($p{=}0.008$) and \textit{AR-video} ($p{=}0.031$), and that \textit{AR-video} also outperformed \textit{Video} ($p{=}0.031$). Figure~\ref{fig:study1_likert} shows the broader item-level pattern: responses shifted toward the favorable end under \textit{R$^3$Coach} across Q1--Q6, with a stronger separation on Q2--Q6 and a smaller but still positive shift on Q1.

Interview responses clarified this pattern. In the baseline conditions, participants found the mirror useful for basic checking, but still had to shift attention among the instructional content, the mirror, and their own body. Several noted that the mirror mainly supported front-view verification rather than a fuller understanding of body configuration. One participant explained, \textit{``R$^3$Coach's 360-degree self-view gave me a more complete understanding of my posture.''} Another emphasized continuity: \textit{``R$^3$Coach was more convenient to operate, and the learning experience felt very smooth.''}

Compared with the two video baselines, both of which included a mirror, \textit{R$^3$Coach} supported closer matching to the reference pose in the final unassisted hold and fewer recorded interruption events. Participants also gave higher ratings of learning support and perceived practice continuity. These findings support the practical value of connecting self-observation, movement selection, and corrective guidance within one training workflow.

\subsection{Study 2: Recommendation Ablation}
\subsubsection{Participants and Design}
We recruited 6 domain experts (4 female, 2 male) from yoga, Tai chi, Baduanjin, Pilates, and mobility training (age: $M{=}33.50$, $SD{=}6.09$; practice: $M{=}11.33$ years, $SD{=}2.58$; coaching: $M{=}5.83$ years, $SD{=}2.48$). All experts had at least three years of fitness-coaching experience. Practice and coaching years represent cumulative experience summed across domains.

We constructed 40 recommendation cases that varied the learner's current pose, intended practice goal, and implied exercise category. Each case included an anchor pose $p_a$ and a spoken preference $q_{\text{raw}}$ describing a desired body focus, movement style, or exercise goal. We compared four retrieval variants. \textit{Full Retriever} used Receiver to form a text query from both inputs and retrieved candidates using five genre-specific text retrievers. \textit{Pose-derived Query} and \textit{Preference-only Query} formed text queries from only the anchor pose or spoken preference, respectively, while retaining the same five retrievers. \textit{Single-Retriever} used the full query from both inputs but replaced the five genre-specific retrievers with one text retriever over the entire library.

Each expert evaluated all four variants for every case, with blinded condition labels. We randomized case order and shuffled the four variants within each case.

\subsubsection{Procedure}
Experts reviewed the anchor pose, the transcribed spoken preference, and animated previews of each top-$5$ candidate set, then rated the set. They completed the 40 cases in four blocks of 10, with a 5-minute break between blocks, and spent about 2 minutes per case on average. After completing the ratings, experts discussed retrieval mismatches, category control, and the usefulness of recommendations grounded in the learner's starting state in a short interview. Each session lasted approximately 100 minutes.

\subsubsection{Measures}
Experts rated each top-$5$ candidate set on five items: ``This candidate set is compatible with the learner's current anchor pose,'' ``This candidate set matches the learner's stated intent,'' ``This candidate set stays within the exercise category or style implied by the learner's request,'' ``This candidate set provides appropriate next-practice options from the learner's current state,'' and ``I would feel comfortable showing this candidate set to a novice learner in this situation.'' We averaged the five ratings into one \textbf{Recommendation Appropriateness Score} for each expert, case, and retrieval variant. Interview questions asked whether mismatches arose from the starting-state description, spoken intent, or absence of genre-specific retrieval, and whether the recommendations could reduce manual searching for novice learners.

We analyzed these scores with a linear mixed-effects model, using retrieval variant as a fixed effect and random intercepts for expert and recommendation case, followed by Holm-corrected post hoc comparisons of the estimated marginal means.

\begin{figure}[tbp]
  \centering
  \includegraphics[width=\linewidth]{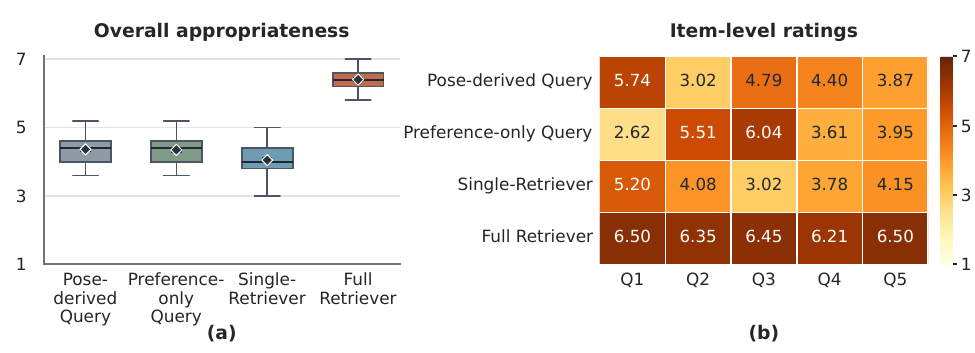}
      \par\vspace{-9pt}
  \caption{Study~2 recommendation appropriateness. (a) Boxplots show composite scores across expert--case evaluations, and diamonds show means with confidence intervals. (b) Item-level mean ratings for anchor-pose compatibility (Q1), intent match (Q2), category consistency (Q3), next-step options (Q4), and suitability for novice learners (Q5). Rows compare the four retrieval variants.}
  \Description{Two panels compare recommendation appropriateness across four retrieval variants on seven-point rating scales. (a) Boxplots, from left to right, show Pose-derived Query, Preference-only Query, Single-Retriever, and Full Retriever. Boxes span the middle half of scores with median lines; diamonds mark means and short bars show approximate 95 percent confidence intervals, calculated across expert-case scores as the mean plus or minus 1.96 standard errors. The first two distributions overlap, Single-Retriever is slightly lower, and Full Retriever is distinctly higher. (b) A heatmap uses the same variants as rows and criteria Q1 through Q5 as columns. Cells print mean ratings to two decimals, with darker shading for higher ratings. Full Retriever scores range from 6.21 to 6.50. Pose-derived Query scores higher on pose compatibility than intent match; Preference-only Query shows the reverse and rates category consistency highly. Single-Retriever's lowest item is category consistency.}
      \par\vspace{-10pt}
  \label{fig:study2_composite}
\end{figure}

\subsubsection{Results}
Across the four variants, \textit{Full Retriever} achieved the highest Recommendation Appropriateness Score ($M{=}6.40$, $SD{=}0.30$), followed by \textit{Pose-derived Query} ($M{=}4.36$, $SD{=}0.41$), \textit{Preference-only Query} ($M{=}4.35$, $SD{=}0.42$), and \textit{Single-Retriever} ($M{=}4.05$, $SD{=}0.39$). A likelihood-ratio test showed a significant main effect of retrieval variant ($LR\,\chi^2(3){=}1871.84$, $p{<}.001$). Holm-corrected post hoc comparisons showed that \textit{Full Retriever} outperformed \textit{Pose-derived Query} ($\Delta{=}2.04$, $p{<}.001$), \textit{Preference-only Query} ($\Delta{=}2.05$, $p{<}.001$), and \textit{Single-Retriever} ($\Delta{=}2.35$, $p{<}.001$). Across all 240 expert-case evaluations, \textit{Full Retriever} was always the highest-scored variant.

Figure~\ref{fig:study2_composite} shows the composite scores and item-level ratings. Among the ablations, \textit{Pose-derived Query} received the highest mean rating for anchor-pose compatibility, whereas \textit{Preference-only Query} received the highest mean ratings for intent match and category consistency. \textit{Full Retriever} scored highest on all five items, including next-step suitability ($M{=}6.21$) and suitability for novice learners ($M{=}6.50$).

In interviews, E3 noted that \textit{Single-Retriever} recommendations could match the requested movement focus while drifting outside the requested exercise category. E4 and E6 reported that \textit{Full Retriever}'s candidate lists were closest to what they would recommend to a novice learner.

These findings suggest that recommending the next practice movement benefits from combining the learner's current pose with their intended goal. The two single-input variants retained different aspects of recommendation quality, while \textit{Full Retriever} received the highest expert ratings for next-step suitability and suitability for novice learners. This supports Recommendation's role in linking the learner's current body state to an appropriate practice option.

\subsection{Study 3: Responsive Guidance Ablation}
\subsubsection{Participants and Design}
We recruited 18 novice learners for Study~3 (age: $M{=}25.33$ years, $SD{=}4.41$). None had participated in Study~1. They were adults with no coaching experience and limited formal training in the target activity categories. Their weekly low-intensity exercise frequency averaged 1.39 sessions ($SD{=}1.09$). Four reported prior XR experience ($M{=}10.50$ months, $SD{=}3.70$).

We used a within-subject design with three feedback conditions. \textit{Full} presented both a textual corrective cue and a generated corrective transition. \textit{Cues-only} presented only the textual corrective cue. \textit{Transition-only} presented only the generated corrective transition. We preselected target clips from the fitness library to evaluate feedback independently of recommendation. Each participant completed six analyzable correction trials, two per feedback condition. Condition order was randomized for each participant.

\subsubsection{Procedure}
Participants first completed a 3-minute tutorial. In each trial, they watched the target clip, attempted the movement once without corrective assistance, and used ``snap'' to capture their current pose. R$^3$Coach grounded this pose within the clip, identified the most relevant target pose, and computed the discrepancy between the two. If at least one body-region mean discrepancy exceeded its threshold, participants received the assigned feedback and immediately tried again. If no body-region mean discrepancy exceeded its threshold, the system provided brief encouragement, and we replaced the clip with a reserve item from the same stimulus pool and excluded the original attempt from the analysis.

After two analyzable trials under each condition, participants completed a six-item questionnaire. At the end of the study, they completed a final preference form and a 2-minute semi-structured interview about how understandable and actionable the feedback felt during practice. Each session lasted approximately 25 to 35 minutes.

\subsubsection{Measures}
We measured three outcomes. \textbf{Correction Gain} was the improvement in pose similarity from the initial attempt to the attempt after feedback, relative to the grounded target pose, using the same root-normalized L2-based metric as in Study~1. \textbf{Current-State Grounding} was the rating for ``The feedback reflected my current posture.'' \textbf{Guidance Actionability Score} was the mean of the remaining five questionnaire items: ``I understood what was wrong with my movement,'' ``I knew what I should change,'' ``I could immediately act on the feedback,'' ``The correction path toward the target was clear,'' and ``After receiving the feedback, I felt confident that I could improve the movement.''

The final preference form asked which feedback type was easiest to follow, which made the correction path clearest, and which participants would prefer for home practice. Interview questions addressed what made the feedback immediately actionable, what became clearer after receiving it, and what remained difficult to interpret.

For Correction Gain, we averaged the two analyzable trials within each participant and condition. We analyzed all three outcomes at the participant level using Friedman tests, followed by Holm-corrected Wilcoxon signed-rank comparisons when the omnibus effect was significant. We report Kendall's $W$ as the omnibus effect size.

\begin{figure}[tbp]
  \centering
  \includegraphics[width=\linewidth]{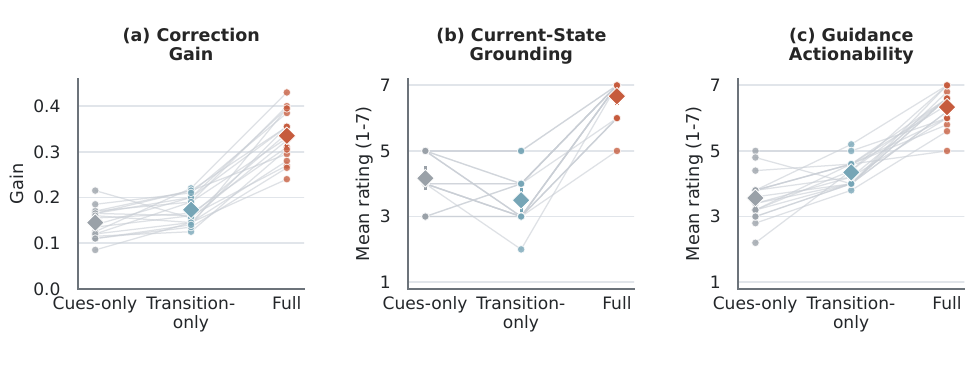}
      \par\vspace{-15pt}
  \caption{Study~3 outcomes. Lines connect each participant's measurements across conditions. Diamonds and error bars show condition means and confidence intervals.}
  \Description{Three paired dot-and-line plots compare Cues-only, Transition-only, and Full feedback in Study 3. Full combines textual corrective cues and generated corrective transitions. Horizontal axes list the conditions in that order. Vertical axes show (a) unitless Correction Gain, with ticks from 0.0 to 0.4; (b) Current-State Grounding, rated from 1 to 7; and (c) Guidance Actionability, rated from 1 to 7. Circles show participant values, lines connect each participant's conditions, and diamonds mark means with approximate 95 percent confidence intervals calculated as the mean plus or minus 1.96 standard errors. Full has the highest mean in every panel. Transition-only exceeds Cues-only in correction gain and actionability, while Cues-only exceeds Transition-only in current-state grounding.}
      \par\vspace{-15pt}
  \label{fig:study3_paired}
\end{figure}

\subsubsection{Results}
\textit{Full} produced the largest Correction Gain ($M{=}0.34$, $SD{=}0.05$), compared with \textit{Cues-only} ($M{=}0.15$, $SD{=}0.03$) and \textit{Transition-only} ($M{=}0.17$, $SD{=}0.03$). A Friedman test showed an effect of feedback condition ($\chi^2(2){=}31.00$, $p{<}.001$, $W{=}0.86$).

\textit{Full} also received the highest Current-State Grounding ratings ($M{=}6.67$, $SD{=}0.59$), compared with \textit{Cues-only} ($M{=}4.17$, $SD{=}0.79$) and \textit{Transition-only} ($M{=}3.50$, $SD{=}0.79$), with a condition effect ($\chi^2(2){=}31.39$, $p{<}.001$, $W{=}0.87$). \textit{Full} received the highest Guidance Actionability Scores ($M{=}6.33$, $SD{=}0.54$), followed by \textit{Transition-only} ($M{=}4.34$, $SD{=}0.39$) and \textit{Cues-only} ($M{=}3.57$, $SD{=}0.69$), again with a condition effect ($\chi^2(2){=}33.72$, $p{<}.001$, $W{=}0.94$). \textit{Full} outperformed both ablations on each of the three outcomes in Holm-corrected pairwise comparisons (all $p{<}.001$).

The two ablations showed different strengths. \textit{Cues-only} received higher Current-State Grounding ratings than \textit{Transition-only} ($p{=}0.015$), whereas \textit{Transition-only} produced greater Correction Gain ($p{=}0.002$) and higher Guidance Actionability Scores ($p{=}0.001$).

Item-level mean ratings helped explain this difference. \textit{Cues-only} received higher mean ratings for understanding what was wrong with the movement ($M{=}4.17$) than \textit{Transition-only} ($M{=}3.50$). \textit{Transition-only} received higher mean ratings for being able to act immediately ($M{=}4.67$, compared with $3.28$ for \textit{Cues-only}) and seeing a clear correction path ($M{=}4.72$, compared with $3.33$). \textit{Full} received the highest mean ratings on all six items. The contrast between the ablations suggests complementary roles for the two feedback forms: textual cues supported understanding of the current movement error, while generated transitions conveyed how to carry out the correction. For trials that triggered correction, presenting both forms yielded the greatest immediate gains in pose similarity and the highest perceived actionability. These findings support pairing an explanation of the mismatch with a demonstration of the corrective movement (Figure~\ref{fig:study3_paired}).

\section{Discussion}
We presented R$^3$Coach, a multi-agent XR system that supports low-intensity fitness practice through Reconstruction, Recommendation, and Responsive Guidance. Informed by exercise-prescription principles and formative interviews, this training paradigm connects awareness of the learner's current posture, movement selection based on their goals, and guidance for making corrective adjustments. R$^3$Coach implements these capabilities through live motion reconstruction, pose- and intent-based recommendation, and corrective cues paired with generated motion transitions. A comparative study and two ablation studies demonstrated the system's support for immediate task performance and practice continuity, and examined how its recommendation and feedback components contribute to that support.

\subsection{Limitations}
\ssection{Reconstruction Accuracy and Body Calibration.}
R$^3$Coach uses live motion reconstruction to provide a shared body representation for self-observation, movement recommendation, and corrective guidance. Occlusion, unusual body configurations, and fast motion can affect reconstruction accuracy and, consequently, the pose comparisons that inform guidance. Pose comparison also uses default body-shape parameters without calibrating individual body proportions.

\ssection{Study Scope and Evaluation.}
Our studies examined how R$^3$Coach supports immediate movement performance and practice continuity for novice learners in low-intensity fitness activities. We assessed performance by measuring how closely participants matched the reference pose during a final unassisted hold and how much their posture improved after corrective feedback. These evaluations focused on short-term practice outcomes within the study tasks. Future studies can extend this assessment to movement quality across complete routines, long-term skill retention, and transfer to new movement tasks.

\subsection{Future Work}
\ssection{Motion Reconstruction and Individual Calibration.}
Future work could improve reconstruction robustness under occlusion, unusual body configurations, and rapid movement, while exploring individual body-proportion calibration. These efforts could improve the shared body representation and pose comparison, providing a more reliable basis for self-observation, movement recommendation, and corrective guidance.

\ssection{Broader Activity Coverage.}
The training paradigm could also be extended to faster or more explosive activities, such as dance or high-intensity interval training (HIIT). Such extensions would require broader motion data, reconstruction suited to rapid movement, and guidance that learners can readily interpret and follow under greater physical demand. Evaluation tasks and measures should reflect these activities' requirements for rhythm, coordination, and continuous movement performance.

\ssection{Skill Retention and Transfer.}
Longer-term studies could examine skill retention and transfer through delayed unassisted practice and new movement tasks. Combining reconstructed alignment measures with expert assessments of complete movement sequences could further examine how the system supports progression from immediate posture correction to sustained movement learning.

\bibliographystyle{IEEEtran}
\bibliography{references}

\end{document}